\documentclass[aps,pre,reprint,amsmath,amssymb,longbibliography,nofootinbib]{revtex4-2}
\usepackage{bm,graphicx,booktabs}
\usepackage[hidelinks]{hyperref}
\newcommand{\dd}{\mathrm{d}}
\newcommand{\g}{\dot\gamma}
\newcommand{\pout}{p_{\mathrm{out}}}
\newcommand{\Sdrag}{S_{\mathrm{drag}}}
\newcommand{\etad}{\eta_{\mathrm{drag}}}

\begin{document}
\title{Stress feedback and population transfer in an overdamped model of discontinuous shear thickening}
\author{Hisao Hayakawa}
\email{hisao@yukawa.kyoto-u.ac.jp}
\affiliation{Yukawa Institute for Theoretical Physics, Kyoto University, Kitashirakawa-Oiwakecho, Sakyo 606-8502, Japan}
\author{Satoshi Takada}
\email{takada@go.tuat.ac.jp}
\affiliation{Department of Mechanical Systems Engineering,
Tokyo University of Agriculture and Technology,
2-24-16 Naka-cho, Koganei, Tokyo 184-8588, Japan}
\author{Makoto R. Kikuchi}
\email{m-kikuchi@st.go.tuat.ac.jp}
\affiliation{Department of Mechanical Systems Engineering,
Tokyo University of Agriculture and Technology,
2-24-16 Naka-cho, Koganei, Tokyo 184-8588, Japan}
\date{\today}

\begin{abstract}
Dry friction is unnecessary for discontinuous shear thickening in the overdamped two-well model studied here.
The mean particle shear stress distorts the potential, which in turn redistributes probability between and within the wells.
We solve the stationary Smoluchowski equation self-consistently and determine stability at fixed shear rate in the slow-feedback limit.
Even at uniform mobility, feedback driven by either the drag shear stress or its symmetric part produces two attracting flowing states over a range of shear rates and a hysteretic viscosity jump.
For symmetric feedback, the particle viscosity is proportional to the transverse second moment of the stationary distribution.
This identity allows us to separate the contributions to the feedback gain.
At a representative point on the intermediate branch, the contribution from transfer into the outer well alone exceeds the instability threshold of unity.
At the cusp where the two folds meet ($\kappa_c\simeq1.07$ at uniform mobility), the largest contribution comes from the change in the conditional transverse second moment within the outer region.
A two-state reduction gives a fold criterion in terms of the viscosity contrast and the sensitivity of the outer occupation to distortion.
An exactly solvable harmonic model shows how saturation of the distortion can sustain an attracting high-viscosity branch.
\end{abstract}

\maketitle

%%%%%%%%%%%%%%%%%%%%%%%%%%%%%%
\section{Introduction}
%%%%%%%%%%%%%%%%%%%%%%%%%%%%%%

Discontinuous shear thickening (DST) is an abrupt increase in apparent viscosity as the shear rate is increased.
Rheological measurements have established strong thickening and dilatancy in concentrated dispersions~\cite{p1,p4}.
Particle shape, confinement, and the approach to a limiting packing fraction affect the accessible thickened states~\cite{p6,p8}.
Measurements on nearly hard-sphere colloids characterize the viscosity and normal stresses on the thickened branch~\cite{p5}.
Normal-stress differences supply information beyond the shear viscosity, and their interpretation requires attention to the stress convention and the contributions of hydrodynamic and contact forces~\cite{n67}.
Reviews distinguish steady thickening, shear jamming, and the formation of jammed fronts under impact~\cite{p3,n6,ness,p7}.
We ask whether a change in the distribution of particle configurations can sustain a jump between two homogeneous flowing states even when the mobility is the same in both states.

The viscosity of a dense suspension is sensitive to particle volume fraction, whether the particles interact primarily through the fluid or through direct contacts~\cite{p2,n49,n7,n5}.
Particle-resolved simulations make it possible to vary these interactions separately~\cite{n48}.
Measurements of shear-induced structure and self-diffusion established that the particle arrangement changes under flow~\cite{n63,n64}.
Pair microstructure can affect both rheology and diffusion~\cite{n66}.
Local rheometry can reconstruct a constitutive relation in the presence of nonuniform flow~\cite{n51}, and simulations can relate changes in the rheological regime to the underlying microstructure~\cite{n52}.
These observations motivate a description in which the stress and the population of stress-bearing configurations are determined together.

For dense suspensions in the overdamped, near-hard-particle regime, frictional contact activation provides a well-established mechanism for DST.
Seto \textit{et al.} found an abrupt increase in viscosity when contacts become frictional~\cite{p11}.
Mari \textit{et al.} identified low- and high-stress rheologies associated with predominantly lubricated and frictional motion~\cite{p9}.
Work addressing microscopic mechanisms and lubrication clarifies how access to contacts changes the response near jamming~\cite{n14,n20}.
Shear-reversal experiments resolve hydrodynamic and contact contributions to continuous thickening~\cite{n93}.
Measurements of pairwise friction and normal stresses probe how surface properties enter the rheology~\cite{n15,n133}, while simulations varying the friction coefficient quantify its effect on steady flow~\cite{n55,n59}.
Surface modification can shift a material between yielding and thickening~\cite{n61,n10}.
In attractive suspensions, contact networks can enhance thickening, and adhesion or cohesion changes the range of stresses over which yielding, thickening, and shear jamming occur~\cite{n109,n110,n113,n114}.

A complementary line of work connects thickening to the mechanics of jamming.
Force chains and the fragility of stress-bearing structures provide a mechanical picture of directional rigidity~\cite{n12,p12,setofragility2019}.
Simulations and scaling theory characterize friction-dependent jamming and the quasistatic limit~\cite{p10,p13,n24,n37}.
Pressure-controlled rheology connects this physics to the viscous number $I_v=\eta_s\g/\mathcal P$, with $\eta_s$ the solvent viscosity and $\mathcal P$ the particle pressure~\cite{p77}.
Work on near-jamming dynamics identifies collective length scales and connects viscous suspension and inertial granular rheology~\cite{n35,n38,n40}, while measurements on hard particles test how far different suspensions can be described by common rheological relations~\cite{n92}.
In the Wyart--Cates construction, short-range repulsion sets the scale for contact activation.
An increasing fraction of frictional contacts lowers the jamming volume fraction and can produce a range of rates with two flowing branches~\cite{p20}.
Appendix~\ref{app:comparison} compares the feedback in our model with two established mechanisms for thickening.
For the Wyart--Cates model, Appendix~\ref{sec:wc} expresses the fold condition in terms of the sensitivity of the contact fraction to particle pressure.

Holmes \textit{et al.} obtained S-shaped flow curves in a schematic mode-coupling model for colloids in which stress strengthens the memory of density fluctuations~\cite{holmes2005}.
In our model the stress distorts a configurational potential. We can therefore calculate how much of the stress response comes from shifts in occupation and how much comes from changes in the distribution within each well.

Inertial suspensions provide a distinct route to an abrupt viscosity increase~\cite{p23,p30,p32,hayakawa2019}.
The quenched and ignited branches differ in their velocity-fluctuation energy.
The corresponding kinetic theory determines the particle temperature and stress from a balance of shear work, drag, and collisions.
Appendix~\ref{sec:inertial} compares the role of velocity fluctuations in this balance with that of positional fluctuations in the overdamped model.

For a quasistatic jump between homogeneous flowing states, the initial branch must lose stability or terminate, and another attracting state must be accessible at the same imposed rate.
We address these two requirements by solving for the stationary branches and testing their stability at fixed shear rate.
Section~\ref{sec:model} introduces the two-well potential and the stress feedback.
Section~\ref{sec:branches} compares the branches with and without dry friction for two choices of feedback stress and locates the onset of bistability.
Section~\ref{sec:discussion} decomposes the feedback gain and derives a criterion for bistability in a two-state model.
Section~\ref{sec:gauss} uses a harmonic potential to examine how saturation can stabilize a high-viscosity branch.
Section~\ref{sec:physical} discusses tests in particle-resolved simulations, and Sec.~\ref{sec:conclusion} summarizes the results.

%%%%%%%%%%%%%%%%%%%%%%%%%%%%%%
\section{Stress feedback in a two-well potential}\label{sec:model}
%%%%%%%%%%%%%%%%%%%%%%%%%%%%%%

Let $\bm r=(x,y)$ denote the particle position, $r=|\bm r|$ its distance from the origin, and $\theta$ the angle measured from the flow direction $x$.
We prescribe the shear flow $\bm v_{\rm flow}(\bm r)=\g y\bm e_x$ and hold the bath temperature $T$ fixed, with Boltzmann's constant set to unity.
The potential is
\begin{equation}
    \begin{gathered}
    U_\mathrm{A}(r,\theta):=V_0(r)-A h(r)\sin 2\theta,\\
    %%%
    h(r)=10z^3-15z^4+6z^5,\\
    %%%
    z=\min\{1,\max\{0,(r-0.7)/0.5\}\},
    \end{gathered}
    \label{eq:potential}
\end{equation}
where the distortion amplitude $A$ has units of energy.
The radial potential $V_0$ has a minimum at the origin, a barrier at $r=1$, and a second minimum at $r=1.2$.
Appendix~\ref{sec:num} specifies the units and the piecewise form of $V_0$ in Eq.~\eqref{eq:V0}.
We use the undistorted barrier radius as the fixed boundary between the inner and outer regions for every $A$.

\begin{figure}
    \centering
    \includegraphics[width=\linewidth]{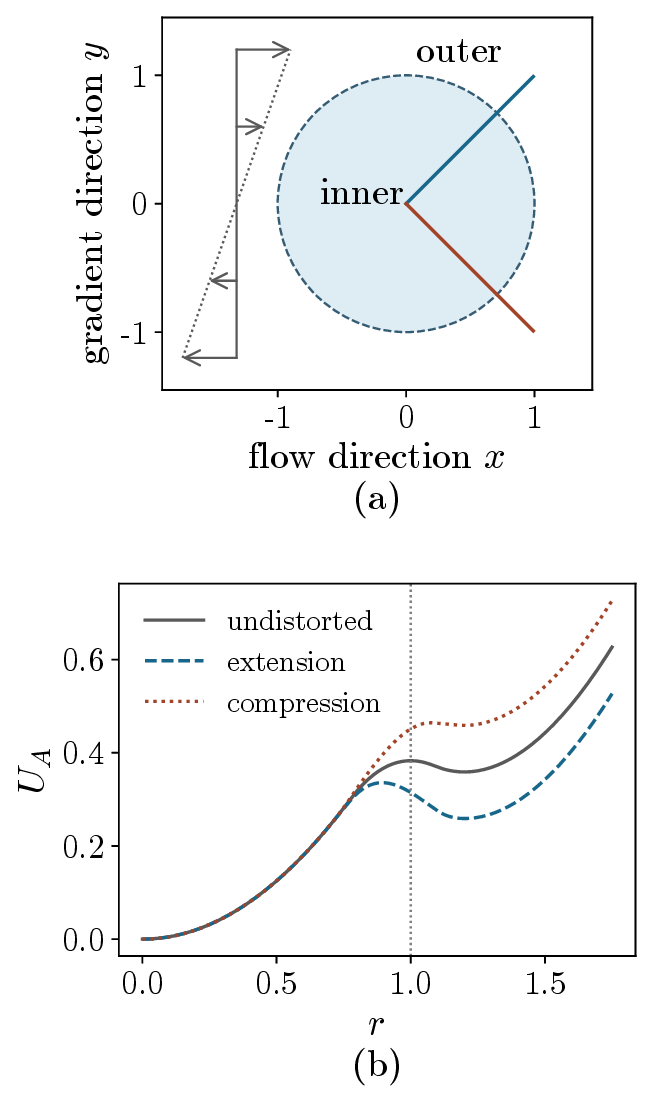}
    \caption{Geometry and energetic bias.
    (a) The circle $r=1$ separates the inner and outer regions. Horizontal arrows indicate the imposed shear.
    Rays mark the extensional and compressional directions.
    (b) Radial profiles of $U_{\rm A}$ at $A=0.10$ along $\theta=\pi/4$ (extension) and $-\pi/4$ (compression), compared with $V_0$.
    The vertical dotted line marks the regional boundary.}
    \label{fig:schem}
\end{figure}

The variable $z$ measures the fractional distance across the interval $0.7<r<1.2$ and is held at zero or one outside it.
The quintic in Eq.~\eqref{eq:potential} is the lowest-degree polynomial joining these values with vanishing first and second derivatives at both ends.
Thus the force due to the distortion and its first spatial derivatives are continuous at the matching radii.
For $A>0$, the radial force due to the distortion, $Ah'(r)\sin 2\theta$, points outward in the extensional quadrants and inward in the compressional quadrants.
The distortion vanishes near the inner minimum and changes the angular energy of the outer well by the full amount $-A\sin 2\theta$ for $r\geq1.2$ [Fig.~\ref{fig:schem}].

For mobility $\mu$, define the trial drift $\bm b_0:=\g y\bm e_x-\mu\nabla U_\mathrm{A}$.
We model dry friction in the outer region by reducing its magnitude. The deterministic drift is $\bm b=s\bm b_0$, with
\begin{equation}
    s=\begin{cases}
      1, & r\leq1\ \text{or}\ v_c=0,\\
      [1-v_c/|\bm b_0|]_+, & r>1,\ v_c>0,\ |\bm b_0|>0,\\
      0, & r>1,\ v_c>0,\ |\bm b_0|=0 .
    \end{cases}
    \label{eq:clip}
\end{equation}
Here $[z]_+:=\max(z,0)$ and $v_c:=\mu_{\rm fr}F_c$, where $\mu_{\rm fr}$ converts the dry-friction force scale $F_c$ to a threshold speed.
In the outer region, if $|\bm b_0|>v_c$, the resistance satisfies
$\mu^{-1}(\bm b_0-\bm b)=(v_c/\mu)\bm b/|\bm b|$.
The drift is then parallel to $\bm b_0$ and has speed $|\bm b_0|-v_c$.
For $|\bm b_0|\leq v_c$ the deterministic drift vanishes.
We retain the same positional diffusion in both regions, including where the drift vanishes.
This modeling choice differs from a Langevin equation with Coulomb friction in velocity space~\cite{hayakawa2005}.
Section~\ref{sec:uniform} examines the limit $v_c=0$.

With $f$ the probability density per unit area and $D:=\mu T$ the position diffusivity, the one-body Smoluchowski equation and the feedback equation are
\begin{equation}\begin{gathered}
    \partial_t f=-\nabla\cdot(\bm b f-D\nabla f),\\
    \tau\dot A=\kappa\Sdrag[f,A;\g]-A ,
    \label{eq:system}
    \end{gathered}
\end{equation}
where the overdot denotes a time derivative and $\tau>0$ is the relaxation time of the distortion.
The scalar $A(t)$ responds to the ensemble-averaged stress and is common to all particles described by $f$.
We take $\kappa>0$ unless specified otherwise. The shear component of the per-particle drag stress is
\begin{equation}
    \Sdrag[f,A;\g]:=\frac{1}{\mu}
    \int y(\g y-b_x)f\,\dd^2r ,
    \label{eq:S_drag}
\end{equation}
with $b_x$ the $x$ component of $\bm b$.
The factor $(\g y-b_x)/\mu$ is the $x$ component of the fluid drag on a particle moving with deterministic drift $\bm b$.
With $b_{0x}=\g y-\mu\partial_x U_\mathrm A$ and $b_x=s b_{0x}$, the slip decomposes as $\g y-b_x=\mu\partial_x U_\mathrm A+(1-s)b_{0x}$.
Thus, Eq.~\eqref{eq:S_drag} gives
\begin{align}
    \Sdrag={}&\langle y\partial_x V_0\rangle
    -A\langle y\partial_x(h\sin2\theta)\rangle\notag\\
    &+\mu^{-1}\langle y(1-s)b_{0x}\rangle ,
    \label{eq:dragdecomp}
\end{align}
where $\langle O\rangle:=\int O(\bm r) f(\bm r)\,\dd^2r$.
The first term in Eq.~\eqref{eq:dragdecomp} is the force moment of the undistorted potential.
The second is the force moment of the distortion, and the third comes from the additional slip caused by dry friction, including sticking.
This last term is confined to $r>1$.
In the absence of dry friction $s=1$, so $\Sdrag=\langle y\partial_x U_\mathrm A\rangle$. If $A=0$ as well, this reduces to $\langle y\partial_x V_0\rangle$.
The drag stress excludes the background solvent stress. Its per-particle units are energy, so the coefficient $\kappa$ in Eq.~\eqref{eq:system} is dimensionless.
The feedback equation evolves $A$ continuously, and the quasistatic jumps below follow from the loss of an attracting branch.

%%%%%%%%%%%%%%%%%%%%%%%%%%%%%%
%%%%%%%%%%%%%%%%%%%%%%%%%%%%%%
\section{Stationary branches under rate control}\label{sec:branches}
%%%%%%%%%%%%%%%%%%%%%%%%%%%%%%
\subsection{Stationary equation and fixed-rate perturbations}
%%%%%%%%%%%%%%%%%%%%%%%%%%%%%%

Define the outer occupation $\pout:=\int_{r>1} f\,\dd^2r$ and the particle viscosity $\etad:=\Sdrag/\g$ for $\g>0$.
At fixed $A$ and $\g$, the forward operator on a density $f$ is
\begin{equation}
    L(A,\g)f:=-\nabla\cdot[\bm b(\bm r;A,\g)f-D\nabla f].
\end{equation}
The stationary density $f_{\rm st}(\bm r;A,\g)$ is defined by
\begin{equation}
    \begin{gathered}
    L(A,\g) f_{\rm st}=0,\quad
    f_{\rm st}\geq 0,\qquad \int f_{\rm st}(\bm r;A,\g)\,\dd^2r=1,
    \end{gathered}
    \label{eq:fst_def}
\end{equation}
with continuous density and normal probability current across $r=1$ and vanishing flux at infinity.
We first solve Eq.~\eqref{eq:fst_def} at prescribed $A$ and $\g$, then impose stress feedback.
Appendix~\ref{app:weak} provides analytical checks on this procedure.
At zero shear and uniform mobility, angular integration of the Gibbs density gives the outer occupation in Eq.~\eqref{eq:bessel}.
Appendix~\ref{app:limits} also explains why the Gibbs construction generally fails in the presence of drift clipping or shear.

For any finite $A$ and $\g$, the far-field drift is $M_\infty\bm r$ plus bounded corrections, where $M_\infty$ has diagonal entries $-\mu$, upper-right entry $\g$, and lower-left entry zero in the benchmark units.
Both eigenvalues of $M_\infty$ are $-\mu$.
A quadratic Lyapunov function $V_Q=\bm r^{\mathsf T}Q\bm r$, with $M_\infty^{\mathsf T}Q+Q M_\infty=-\mathbb I$ and $Q>0$, has generator drift $-r^2+O(r)+2D\operatorname{tr}Q$ at infinity.
This provides confinement.
Nondegenerate diffusion connects the two regions, including where the deterministic drift sticks.
These properties give a unique normalized stationary density for each prescribed pair $(A,\g)$ at $D>0$.
To impose feedback, define the stationary stress $S_{\rm st}(A;\g):=S[f_{\rm st},A;\g]$, where $S=\Sdrag$ unless stated otherwise. The coupled stationary states are the roots of
\begin{equation}
    F(A;\g):=\kappa S_{\rm st}(A;\g)-A=0.
    \label{eq:F}
\end{equation}

Multiple stationary states at a given rate therefore arise through the self-consistency condition~\eqref{eq:F}.
Consider a root $A_0$ at fixed $\g$ and denote its density by $\bar f(\bm r):=f_{\rm st}(\bm r;A_0,\g)$.
We seek a normal mode of the coupled linearized dynamics by taking, to first order in a small parameter $\epsilon$,
\begin{align}
    f(\bm r,t)&:=\bar f(\bm r)+\epsilon u(\bm r)e^{\lambda t},\quad
    A(t):=A_0+\epsilon a_1 e^{\lambda t}.
    \label{eq:modeA}
\end{align}
Here $u(\bm r)$ is the density component of the eigenmode and $a_1$ is its scalar distortion component.
Conservation of probability requires $\int u\,\dd^2r=0$.
The growth rate is $\operatorname{Re}\lambda$.
For a complex mode the physical perturbation is the real part.

Write $S:=\int \Phi(\bm r;A,\g) f(\bm r,t)\,\dd^2r$, with $\Phi:=y(\g y-b_x)/\mu$ for drag feedback.
Define $L_0:=L(A_0,\g)$, $L_A:=\partial_A L|_{A_0,\g}$, and $\Phi_0:=\Phi(\bm r;A_0,\g)$.
At fixed density the derivative of stress with respect to $A$ is
\begin{equation}
    S_A^{\rm dir}:=\int\bar f\,\partial_A\Phi\big|_{A_0,\g}\,\dd^2r.
\end{equation}
Inserting Eq.~\eqref{eq:modeA} into Eq.~\eqref{eq:system} gives the eigenvalue equations
\begin{equation}
    \begin{aligned}
    (\lambda-L_0)u&=a_1 L_A\bar f,\\
    (\tau\lambda+1)a_1&=\kappa\bigl[a_1 S_A^{\rm dir}
        +\langle\Phi_0,u\rangle\bigr],
    \end{aligned}
    \label{eq:coupled_mode}
\end{equation}
where $\langle\Phi_0,u\rangle:=\int\Phi_0 u\,\dd^2r$. For $a_1\ne0$, if $\lambda$ is outside the spectrum of $L_0$ restricted to zero-integral perturbations, solve the first equation for $u=a_1\mathcal R(\lambda)L_A\bar f$.
The second then becomes
\begin{align}
    \tau\lambda+1
    &=\kappa\left[S_A^{\rm dir}
    +\langle\Phi_0,\mathcal R(\lambda)L_A\bar f\rangle\right],
    \label{eq:fullsus}\\
    \mathcal R(\lambda)&:=(\lambda-L_0)^{-1}\quad
    \text{on the zero-integral subspace}.\notag
\end{align}
A density mode with $a_1=0$ instead satisfies $L_0u=\lambda u$ and $\langle\Phi_0,u\rangle=0$ for $\kappa>0$.
For spectral values of $L_0$ on the zero-integral subspace,
the coupled eigenvalue equations~\eqref{eq:coupled_mode}
must be used directly.
Differentiating Eq.~\eqref{eq:fst_def} at fixed $\g$ gives $L_0\partial_A f_{\rm st}=-L_A\bar f$ and $\int\partial_A f_{\rm st}\,\dd^2r=0$.
Thus, at $\lambda=0$ the expression in brackets in Eq.~\eqref{eq:fullsus} is $\partial_A S_{\rm st}(A_0;\g)$, including both the change in density and the explicit change in the stress integrand.
The rate derivative of $F$ can be obtained by differentiating the stationary problem with respect to $\g$ and including the explicit rate dependence of $\Phi$.

%%%%%%%%%%%%%%%%%%%%%%%%%%%%%%
\begin{figure}[htbp]
    \centering
    \includegraphics[width=\linewidth]{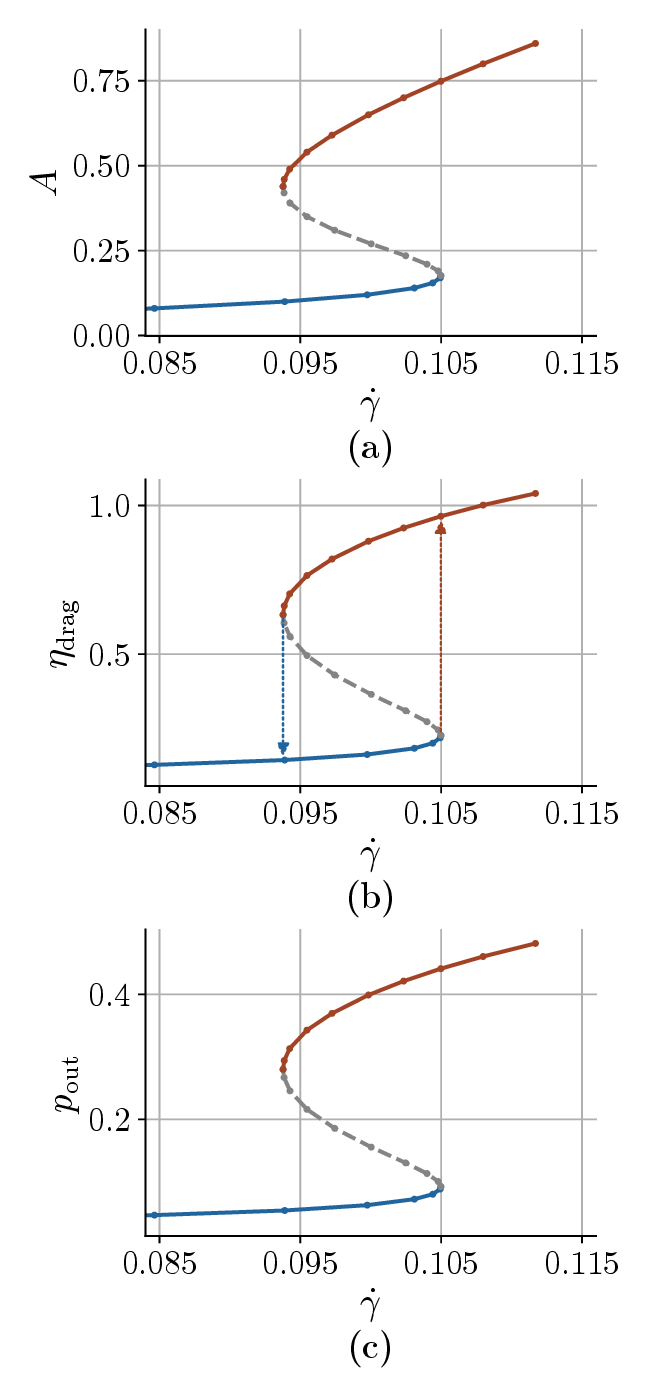}
    \caption{Self-consistent branches for drag feedback at $\kappa=7.4$ and $v_c=2$.
    At each prescribed $A$, we vary $\g$ and solve the stationary Smoluchowski equation until Eq.~\eqref{eq:F} holds.
    Solid segments are attracting and the dashed segment is repelling in the slow-feedback limit.
    Arrows in (b) indicate branch changes under slow upward and downward rate ramps.
    Units are given in Appendix~\ref{sec:num}. The viscosity excludes the solvent contribution.}
    \label{fig:branches}
\end{figure}

\subsection{Slow-feedback limit and computation of the jumps}
%%%%%%%%%%%%%%%%%%%%%%%%%%%%%%
When the density at fixed $A$ relaxes much faster than the distortion evolves, the density follows $f_{\rm st}(\bm r;A(t),\g)$ to leading order, and the feedback reduces to $\tau\dot A=F(A;\g)$.
Define $F_A:=\partial_A F$, $F_{AA}:=\partial_A^2 F$, and $F_{\g}:=\partial_{\g}F$.
The slow eigenvalue is $F_A/\tau$ to leading order in $1/\tau$. A root attracts for $F_A<0$ and repels for $F_A>0$.
For the quasistatic sweeps below, we take the sweep rate to zero in this reduced dynamics. The system follows an attracting branch until it reaches a fold.

Let $A_f$ be the distortion at a fold and let $\g_f$ denote the imposed shear rate at that fold.
At $(A_f,\g_f)$ a regular fold satisfies
\begin{equation}
    F=F_A=0,\qquad
    F_{AA}\ne0,\qquad
    F_{\g}\ne0.
    \label{eq:regularfold}
\end{equation}
With $\delta A:=A-A_f$ and $\delta\g:=\g-\g_f$, expanding the reduced equation gives
\begin{equation}
    \tau\,\delta\dot A
    =F_{\g}\delta\g
    +\tfrac12 F_{AA}(\delta A)^2
    +o\bigl(|\delta\g|+|\delta A|^2\bigr).
    \label{eq:foldnormal}
\end{equation}
The derivatives in Eq.~\eqref{eq:foldnormal} are evaluated at the fold.
Along a stationary branch parameterized by $A$, $\dd\g/\dd A=-F_A/F_{\g}$, and at the fold $\dd^2\g/\dd A^2=-F_{AA}/F_{\g}$.
Just beyond the fold, the sign of $F$ near the vanished root sets the direction of motion in the reduced dynamics
$\tau\dot A=F(A;\g)$.
If the first stationary root reached in this direction is
attracting, it is the landing state.
In the quasistatic limit, its distortion $A_{\rm land}$ satisfies $F(A_{\rm land};\g_f)=0$ and $F_A(A_{\rm land};\g_f)<0$.
Its viscosity is $S_{\rm st}(A_{\rm land};\g_f)/\g_f$.

At finite $\tau$, stability also depends on the response at nonzero frequency in Eq.~\eqref{eq:fullsus}.

%%%%%%%%%%%%%%%%%%%%%%%%%%%%%%
For the two-well benchmark we set $T=0.05$, $\mu=1$, $\kappa=7.4$, and $v_c=2$.
We solve Eq.~\eqref{eq:fst_def} using the conservative finite-volume flux in Eq.~\eqref{eq:sgflux} of Appendix~\ref{sec:num}.
The plotted branches come from solving $F(A;\g)=0$ in $\g$ at prescribed $A$.
Independently, the fold search solves the two equations $F=0$ and $F_A=0$, evaluating $F_A$ with centered differences at fixed $\g$ and step $10^{-3}$ in $A$.
We locate the landing root by a separate scalar search in $A$.
Figure~\ref{fig:branches} and Table~\ref{tab:roots} report the resulting branches and the stability assignments.
To check regularity, we evaluate
\begin{equation}
    \begin{aligned}
    F_{AA}&\simeq\frac{F(A+\delta_A;\g)-2F(A;\g)+F(A-\delta_A;\g)}
    {\delta_A^2},\\
    F_{\g}&\simeq\frac{F(A;\g+\delta_\gamma)-F(A;\g-\delta_\gamma)}
    {2\delta_\gamma}
    \end{aligned}
    \label{eq:foldfd}
\end{equation}
using $\delta_A=10^{-3}$ and $\delta_\gamma=2\times10^{-4}$.
For the upward and downward drag-stress folds on the finer grid, $(F_{\g},F_{AA})$ is approximately $(2.13,4.72)$ and $(5.51,-2.19)$, respectively.
Thus, the rate has a local maximum at the upward fold and a local minimum at the downward fold.

%%%%%%%%%%%%%%%%%%%%%%%%%%%%%%
\begin{table}[htbp]
    \centering
    \caption{Stationary roots for drag feedback at $\kappa=7.4$, $v_c=2$, and $\Delta=0.032$.
    The outer population is $\pout=\int_{r>1} f_{\rm st}(\bm r;A,\g)\,\dd^2r$.}
    \label{tab:roots}
    \begin{tabular}{lrrrr}
    \toprule
    Branch at $\g=0.100$ & $A$ & $\pout$ & $\etad=\Sdrag/\g$ & $F_A$\\
    \midrule
    Low & $0.1211$ & $0.0632$ & $0.1637$ & $-0.324$\\
    Middle & $0.2705$ & $0.1559$ & $0.3655$ & $+0.235$\\
    High & $0.6534$ & $0.4005$ & $0.8830$ & $-0.352$\\
    \bottomrule
    \end{tabular}
\end{table}
%%%%%%%%%%%%%%%%%%%%%%%%%%%%%%

Figure~\ref{fig:branches}(b) shows the hysteresis loop in the particle viscosity, and Fig.~\ref{fig:branches}(c) shows the corresponding loop in the outer-region occupation.
At the upward fold ($\g\simeq0.1050$ on the finer grid), $A$ jumps from $0.1763$ to $0.7487$ and $\etad$ from $0.227$ to $0.964$.
The downward fold is near $\g=0.0938$ ($\etad=0.632$ to $0.144$). On the coarser grid the folds occur at $0.1051$ and $0.0951$, with similar jumps.
At $\kappa=0$, the stationary feedback equation fixes $A=0$ and each imposed rate selects a unique density.
The jumps in Fig.~\ref{fig:branches} arise from the finite-amplitude response to $A$.
In the weak-field limit, Appendix~\ref{app:radial} gives $\etad(0)\simeq0.0948$ for this benchmark [Eq.~\eqref{eq:linearvisc}].
To first order, $A=\kappa\etad(0)\g$ is single-valued. At the upward fold, $A/T\simeq3.5$.

%%%%%%%%%%%%%%%%%%%%%%%%%%%%%%
\begin{figure}
    \centering
    \includegraphics[width=\linewidth]{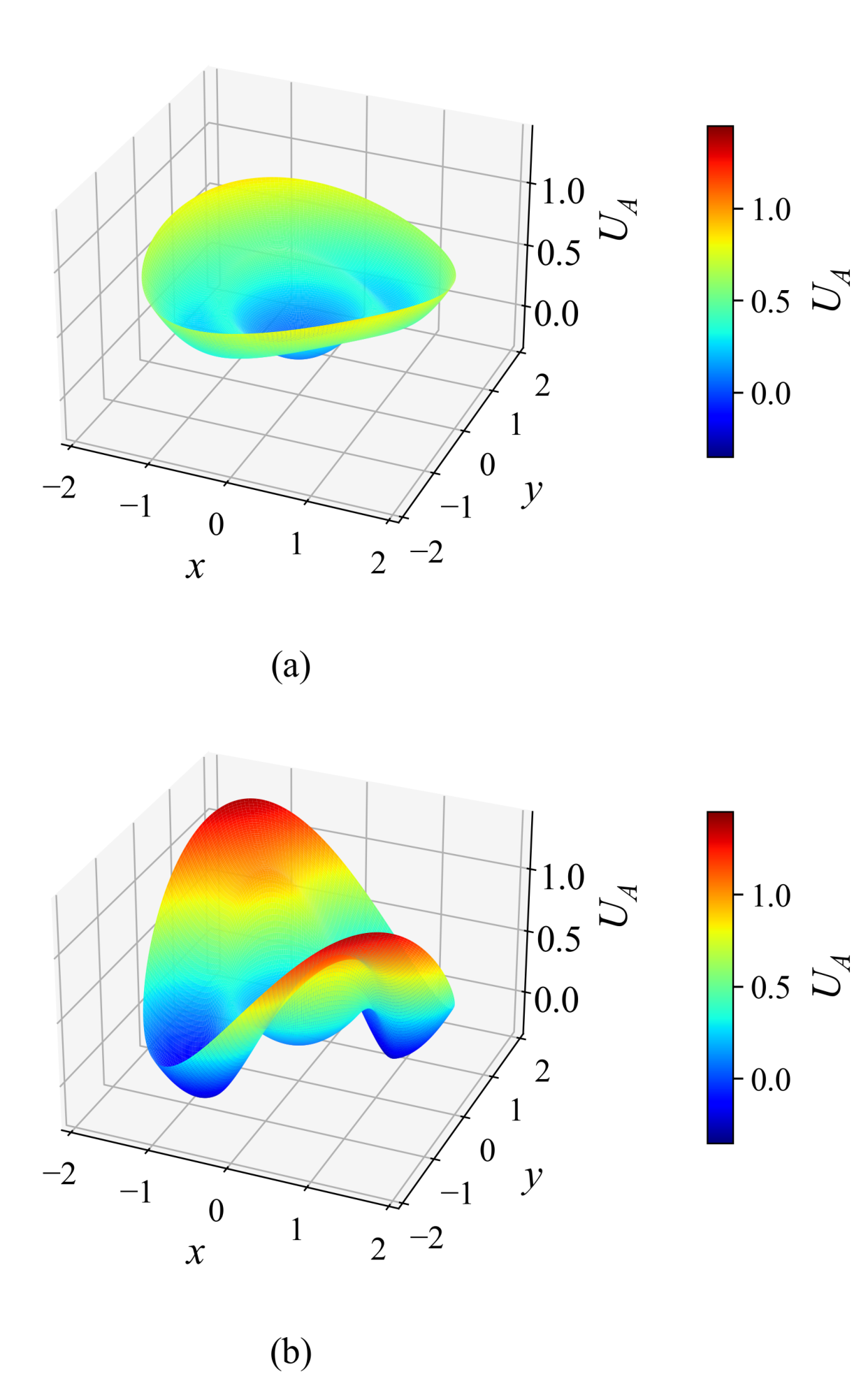}
    \caption{Self-consistent potential energy $U_\mathrm{A}(x,y)$ at the same imposed rate $\g=0.100$ on the (a) low- and (b) high-viscosity branches of Fig.~\ref{fig:branches}.
    Both surfaces use $r\le1.85$, the same viewing angle, and identical energy scales.
    Color and height encode energy.
    Neither encodes probability density.}
    \label{fig:surfaces}
\end{figure}
%%%%%%%%%%%%%%%%%%%%%%%%%%%%%%

Figure~\ref{fig:surfaces} shows what distinguishes the two stable configurations at the same rate. Inside $r=0.7$ their potentials coincide exactly.
Outside $r=1.2$ the energy difference between the compressional and extensional directions is $2A$, increasing from $0.242$ to $1.307$ between the branches.
The orientation of the favored directions is unchanged.
The outer occupation increases from $0.063$ to $0.401$ (Table~\ref{tab:roots}).
We obtain these occupations by integrating the driven stationary density over $r>1$.

%%%%%%%%%%%%%%%%%%%%%%%%%%%%%%
\subsection{Feedback from the symmetric particle stress}
\label{sec:symfeedback}
%%%%%%%%%%%%%%%%%%%%%%%%%%%%%%
The drag tensor in the force-first convention is $S_{ij}:=\langle r_j(v_{{\rm flow},i}-b_i)\rangle/\mu$, with $i$ the force index and $j$ the position index.
In particular, $S_{xy}=\Sdrag$ and $S_{yx}=-\langle xb_y\rangle/\mu$.
To obtain the symmetric part, multiply the Smoluchowski equation by $xy$ and integrate.
Integration by parts gives
\begin{align}
    \frac{\dd}{\dd t}\langle xy\rangle
    &=\langle y b_x+x b_y\rangle+D\langle\nabla^2(xy)\rangle \notag\\
    &=\langle y b_x+x b_y\rangle.
\end{align}
The surface terms vanish in the unbounded confining problem and the isotropic diffusion term has $\nabla^2(xy)=0$.
The density and normal current match at $r=1$.
Thus the instantaneous symmetric stress satisfies
\begin{equation}
    S_{\rm sym}=\frac{S_{xy}+S_{yx}}{2}
    =\frac{1}{2\mu}\left[\g\langle y^2\rangle
    -\frac{\dd\langle xy\rangle}{\dd t}\right].
    \label{eq:syminstant}
\end{equation}
It follows that the stationary stress is
\begin{equation}
    S_{\rm sym}=\frac{\g}{2\mu}\langle y^2\rangle .
    \label{eq:symmoment}
\end{equation}
Using $y b_x-x b_y=s[\g y^2+\mu\partial_\theta U_\mathrm A]$ in the difference of the two shear components gives
\begin{equation}
    \frac{S_{xy}-S_{yx}}{2}
    =\frac{\g}{2\mu}\langle(1-s)y^2\rangle
    -\frac12\langle s\partial_\theta U_\mathrm A\rangle .
    \label{eq:antisym}
\end{equation}
The two terms in Eq.~\eqref{eq:antisym} arise from drift clipping and the torque of the angular potential. Adding the stationary symmetric part recovers the drag-stress identity in Eq.~\eqref{eq:stationarydrag}.
In the numerical continuation we approximate the unbounded-domain stress by Eq.~\eqref{eq:symmoment}. Equation~\eqref{eq:wall} gives the boundary correction for a finite reflecting domain.
For finite $\tau$, the instantaneous symmetric stress in Eq.~\eqref{eq:syminstant} enters the linearization leading to Eq.~\eqref{eq:fullsus}.

We now replace $\kappa S_{xy}$ by $\kappa S_{\rm sym}$ in Eq.~\eqref{eq:system} at the same benchmark parameters.
The upward and downward folds move from $(0.1050,0.0938)$ to $(0.1645,0.1588)$ on the fine grid.
The corresponding derivative pairs $(F_{\g},F_{AA})$ for symmetric feedback are $(1.67,3.15)$ and $(3.06,-1.83)$, obtained with Eq.~\eqref{eq:foldfd}.
At the upward fold the particle viscosity $\eta_{\rm sym}:=S_{\rm sym}/\g$ changes from about $0.16$ to $0.43$ under a slow rate sweep.
At $\g\simeq0.1616$, the three stationary outer occupations are approximately $0.094$, $0.188$ and $0.345$, with $S_{\rm sym}/\g=0.128$, $0.230$ and $0.397$, respectively.
The antisymmetric stress shifts the folds, but the symmetric part alone sustains both branches. This comparison concerns the choice of feedback stress at $v_c=2$. The angular momentum balance of a suspension would also involve the surrounding particles.

%%%%%%%%%%%%%%%%%%%%%%%%%%%%%%
\subsection{DST at uniform mobility}
\label{sec:uniform}
%%%%%%%%%%%%%%%%%%%%%%%%%%%%%%

In the preceding calculations, crossing $r=1$ changes both the typical transverse distance from the flow axis and the law of motion.
To separate these effects, we set $s(\bm r)=1$ throughout Eq.~\eqref{eq:clip} by taking $v_c=0$.
The potential, positional diffusion, imposed shear, and stress coupling retain their benchmark values.
The drift is now $\bm b=\g y\bm e_x-\mu\nabla U_{\mathrm A}$ on both sides of the barrier.
For each trial $A$, we recompute the stationary density with this drift.
The two possible stresses driving the feedback then obey
\begin{align}
    S_{\rm drag}&=\langle y\partial_x U_{\mathrm A}\rangle_{\rm st},&
    S_{\rm sym}&=\frac{\g}{2\mu}\langle y^2\rangle_{\rm st}.
    \label{eq:uniformstress}
\end{align}
The first identity follows by substituting the drift in Eq.~\eqref{eq:S_drag}, and the second follows from the stationary $xy$ moment, Eq.~\eqref{eq:symmoment}.
The angular distortion exerts a torque even at uniform mobility, so the two closures still give distinct predictions.

%%%%%%%%%%%%%%%%%%%%%%%%%%%%%%
\begin{figure}[htbp]
    \centering
    \includegraphics[width=\linewidth]{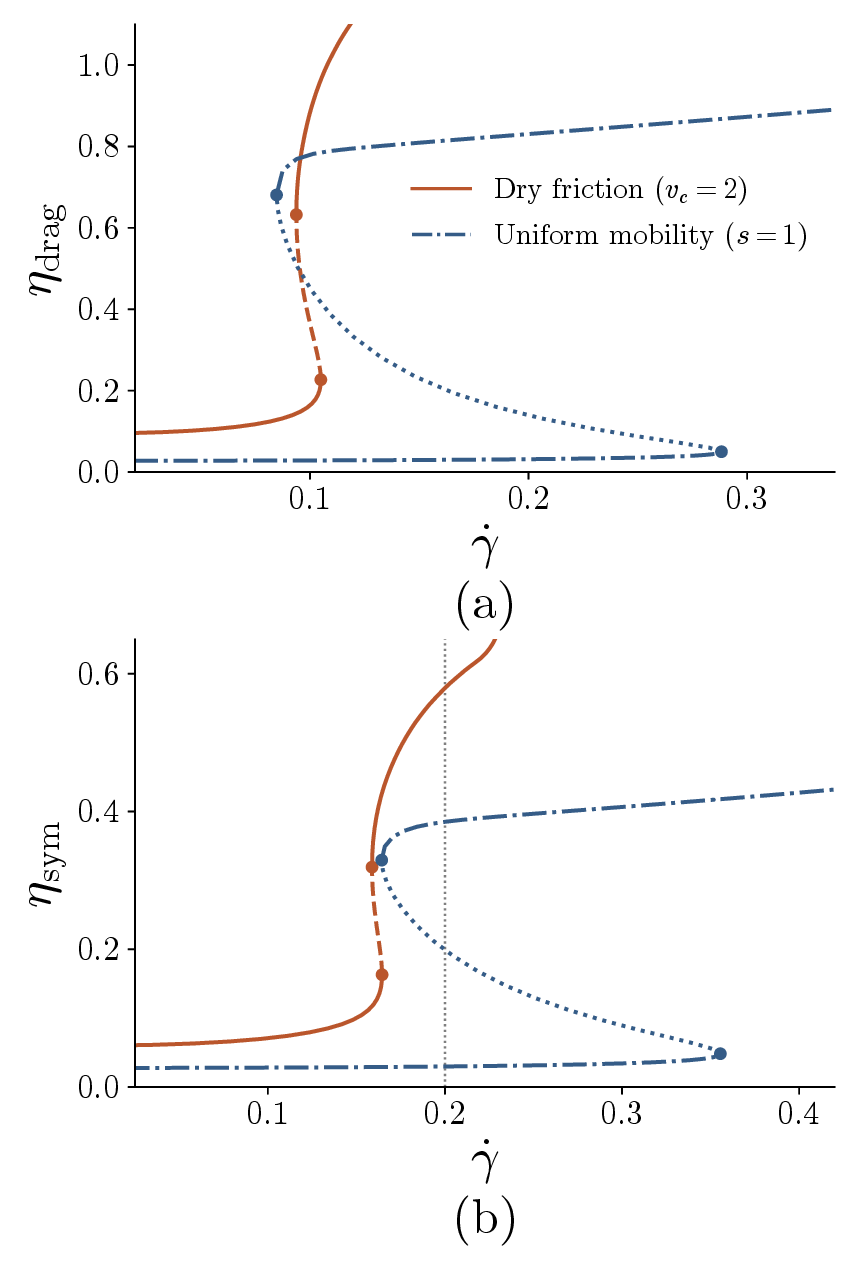}
    \caption{Particle viscosity versus imposed shear rate with outer dry friction ($v_c=2$) and at uniform mobility ($s=1$).
    The feedback and the plotted viscosity use (a) the drag stress and (b) the symmetric stress.
    Each curve solves $A=\kappa S_{\rm st}(A;\g)$ with $T=0.05$, $\mu=1$, and $\kappa=7.4$.
    For $v_c=2$, solid and dashed segments denote attracting and repelling states, respectively, at fixed rate in the slow-feedback limit.
    Dash-dotted and dotted segments denote the corresponding states at uniform mobility.
    Circles mark folds.
    The vertical guide in (b) at $\g=0.20$ intersects the three uniform-mobility branches discussed in the text.}
    \label{fig:uniform}
\end{figure}
%%%%%%%%%%%%%%%%%%%%%%%%%%%%%%

Figure~\ref{fig:uniform} compares solutions of the full stationary equation.
We locate the folds by solving $F=\partial_A F=0$ and label the upper and lower rates by the direction of the quasistatic sweep. With drag feedback, removing dry friction changes $(\g_\uparrow,\g_\downarrow)$ from $(0.1050,0.0938)$ to $(0.2883,0.0846)$.
With symmetric feedback, the pair changes from $(0.1645,0.1588)$ to $(0.3556,0.1643)$.
In each case the interval containing two attracting states widens at these parameters.
The lower fold moves in opposite directions for the two closures.
Both closures therefore retain a hysteretic jump when the dry-friction threshold is set to zero.

Consider symmetric feedback at $\g=0.20$ with $s=1$.
In order of increasing $A$, the three roots are $0.0442$, $0.2945$, and $0.5700$.
The corresponding outer occupations $\pout$ are $0.0185$, $0.5456$, and $0.9945$.
The particle viscosities $A/(\kappa\g)$ are $0.0299$, $0.1990$, and $0.3851$.
The low- and high-viscosity solutions attract in the slow-feedback limit, while the intermediate solution repels.
Thus the two attracting states differ by nearly a factor of thirteen in $\langle y^2\rangle$ at identical mobility and shear rate.
Occupying configurations farther from the flow axis increases the symmetric stress, and the resulting increase in $A$ further favors the outer well in the extensional quadrants.
Section~\ref{sec:discussion} quantifies the contributions from transfer between regions and from changes within each region, both at uniform mobility and with outer dry friction.

%%%%%%%%%%%%%%%%%%%%%%%%%%%%%%
\subsection{Feedback strength and the onset of bistability}
\label{sec:kappa}
%%%%%%%%%%%%%%%%%%%%%%%%%%%%%%

\begin{figure}[htbp]
    \centering
    \includegraphics[width=\linewidth]{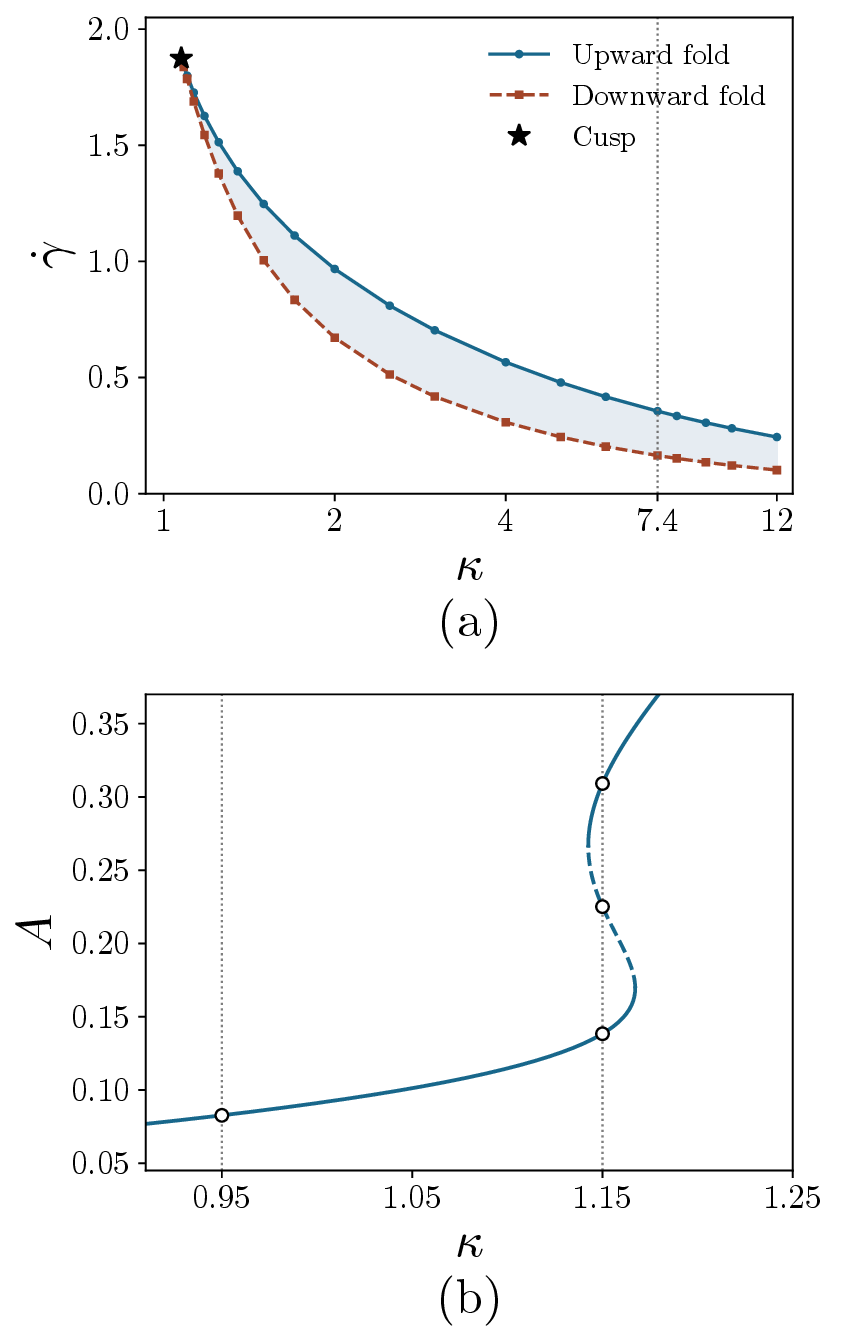}
    \caption{Feedback strength at uniform mobility with symmetric stress.
    (a) The upper and lower fold rates bound the region with two attracting stationary states and one repelling state in the slow-feedback limit.
    Symbols show the computed folds. The horizontal axis is logarithmic.
    The star marks their common endpoint, and the vertical guide marks $\kappa=7.4$.
    (b) Stationary distortion versus coupling at $\g=1.65$.
    Solid and dashed segments denote attraction and repulsion at fixed rate.
    Circles mark the roots at $\kappa=0.95$ and $1.15$.
    Numerical parameters are given in Appendix~\ref{sec:num}.}
    \label{fig:kappascan}
\end{figure}

We vary the stress coupling at fixed $T=0.05$ and $\mu=1$ using symmetric feedback, for which the viscosity can be read directly from the stationary density.
Write $E(A,\g)=\langle y^2\rangle_{\rm st}/(2\mu)$ and $F=\kappa\g E-A$.
A trial distortion $A$ changes the density even when the shear rate is held fixed.
The feedback amplifies this change if the local gain $G=\kappa\g\,\partial_A E$ exceeds one.
A stationary state is attracting for $G<1$ in the slow-feedback limit.
At a fold,
\begin{equation}
    F=0,\qquad F_A=G-1=0.
    \label{eq:kappagain}
\end{equation}
Eliminating $\kappa$ from Eq.~\eqref{eq:kappagain} gives $A\partial_A E=E$ and $\kappa=A/(\g E)$.
This construction uses the stationary response at fixed trial $A$, so it also locates the repelling branch missed by a slow rate sweep.

Figure~\ref{fig:kappascan}(a) follows the two folds of the uniform-mobility benchmark as $\kappa$ decreases.
Near onset the interval contracts to a point at which
\begin{equation}
    F=F_A=F_{AA}=0.
    \label{eq:cusp}
\end{equation}
Appendix~\ref{app:dstcusp} gives the conditions for this coalescence and the local form of the stationary curve.
Eliminating $\kappa$ as in Appendix~\ref{app:critical} reduces Eq.~\eqref{eq:cusp} to two equations for $A_c$ and $\g_c$ [Eq.~\eqref{eq:dstcuspcrit}].
Solving them gives $(\kappa_c,\g_c,A_c)\simeq(1.074,1.88,0.221)$.
The stationary response near this cusp is single-valued for $\kappa<\kappa_c$.
For $\kappa>\kappa_c$, the two attracting branches terminate at different shear rates.
Their separation in rate, $\Delta\g=\g_\uparrow-\g_\downarrow$, vanishes as $(\kappa-\kappa_c)^{3/2}$ on approaching the cusp (Appendix~\ref{app:scaling}).
At $\kappa=7.4$, the scan gives $\g_\uparrow=0.3555$ and $\g_\downarrow=0.1643$ on the $\Delta=0.035$ grid, consistent with the finer-grid values in Sec.~\ref{sec:uniform}.
The critical coupling depends on the potential, bath temperature, and choice of stress.
Even the side of the cusp on which two folds exist can change. For the harmonic example in Sec.~\ref{sec:gauss}, Appendix~\ref{app:harmoniccusp} finds two folds just below the critical coupling.

A fixed-rate section shows what changes at onset [Fig.~\ref{fig:kappascan}(b)].
At $\g=1.65$ and $\kappa=0.95$ there is one root on the continued branch, with $A=0.0827$.
At the same rate and $\kappa=1.15$, the roots have $A=0.1384$, $0.2251$, and $0.3092$, with particle viscosities $0.0729$, $0.1186$, and $0.1629$, respectively.
The signs of $F_A$ are $-,+,-$ in that order. The two attracting states thus differ in viscosity while the mobility, shear rate, and temperature are identical.
At $(\kappa,\g)=(0.95,1.65)$, the local slope along the single stationary branch is $\dd\eta_{\rm sym}/\dd\g\simeq0.029$.

With outer dry friction the interval between the folds is much narrower at the same coupling (Table~\ref{tab:kappafolds}).
Near its endpoint, solving Eq.~\eqref{eq:cusp} is more sensitive to the force discretization at the boundary of the dry-friction region.
With a distortion difference step of $0.008$, grid spacings $0.035$, $0.025$, and $0.020$ give endpoint couplings of $3.11$, $3.58$, and $3.38$, respectively.
This variation limits the dry-friction estimate to roughly $\kappa_c\sim3$--$4$ for this branch pair.
The separation from the uniform-mobility threshold is appreciably larger than the observed mesh variation.

%%%%%%%%%%%%%%%%%%%%%%%%%%%%%%
\begin{table}[t]
    \caption{Lower and upper fold rates for symmetric feedback.
    Each pair bounds the rate interval with two attracting solutions of the reduced slow-feedback dynamics.
    Grid spacings are $0.035$ for $s=1$ and $0.032$ for $v_c=2$.}
    \label{tab:kappafolds}
    \begin{ruledtabular}
    \begin{tabular}{c cc cc}
     & \multicolumn{2}{c}{Uniform mobility} & \multicolumn{2}{c}{Outer dry friction} \\
    $\kappa$ & $\g_\downarrow$ & $\g_\uparrow$ & $\g_\downarrow$ & $\g_\uparrow$ \\
    \hline
    $4$   & $0.3074$ & $0.5661$ & $0.2484$ & $0.2499$ \\
    $5$   & $0.2441$ & $0.4787$ & $0.2126$ & $0.2159$ \\
    $6$   & $0.2028$ & $0.4171$ & $0.1861$ & $0.1907$ \\
    $7.4$ & $0.1643$ & $0.3555$ & $0.1588$ & $0.1645$ \\
    \end{tabular}
    \end{ruledtabular}
\end{table}
%%%%%%%%%%%%%%%%%%%%%%%%%%%%%%
\section{Population transfer and the fold criterion}
\label{sec:discussion}
%%%%%%%%%%%%%%%%%%%%%%%%%%%%%%
\subsection{Population contribution to the feedback gain}
\label{sec:gain}
%%%%%%%%%%%%%%%%%%%%%%%%%%%%%%

We divide configuration space into the inner region $r\leq 1$ and the outer region $r>1$, where $r=|\bm r|$ is measured in units of the barrier radius of the undistorted potential $V_0(r)$.
At fixed distortion $A$ and imposed shear rate $\g$, the stationary probability of finding the particle in the outer region is $ p:= \pout(A,\g)$.
The probability of finding it in the inner region is therefore $1-p$.
The contributions of the two regions to the transverse second moment $\langle y^2\rangle$ are
\begin{equation}
    \begin{aligned}
    M_{\rm out} &:= \int_{|\bm r|>1}
     y^2 f_{\rm st}(\bm r;A,\g)\,\dd^2r ,\\
    M_{\rm in} &:= \int_{|\bm r|\leq 1}
     y^2 f_{\rm st}(\bm r;A,\g)\,\dd^2r .
    \end{aligned}
\end{equation}
To decompose the stationary identity~\eqref{eq:symmoment}, we define conditional viscosities from the transverse moments in each region,
\begin{equation}
    \eta_{\rm in}=\frac{M_{\rm in}}{2\mu(1-p)},\qquad
    \eta_{\rm out}=\frac{M_{\rm out}}{2\mu p}.
\end{equation}
These quantities describe how the two regions contribute to the global moment. A stress calculated directly from the local drag in either region would also involve fluxes across $r=1$.
The exact stationary identity reads $S_{\rm sym}=\g[(1-p)\eta_{\rm in}+p\eta_{\rm out}]$.
We vary the trial distortion at fixed $\g$, solving Eq.~\eqref{eq:fst_def} at each $A$ before imposing self-consistency. Differentiating the identity gives
\begin{align}
    G &:= \kappa\,\partial_A S_{\rm sym}\notag\\
    &= \kappa\g\big[(\eta_{\rm out}-\eta_{\rm in})\partial_A p\notag\\
    &\qquad\quad
    + (1-p)\partial_A\eta_{\rm in}
    +p\,\partial_A\eta_{\rm out}\big].
    \label{eq:gain}
\end{align}
The first term measures the gain due to redistribution between regions. The remaining terms measure the gain due to changes in the two conditional moments. For example, $\partial_A\eta_{\rm out}=(\partial_A M_{\rm out})/(2\mu p)-\eta_{\rm out}(\partial_A p)/p$.

At uniform mobility, the intermediate state at $\kappa=7.4$ and $\g=0.20$ has $A\simeq0.29445$ on the grid with spacing $\Delta=0.025$.
Centered differences with step $0.001$ in $A$ give contributions of approximately $2.1035$, $0.0085$, and $0.1994$, in the order shown in Eq.~\eqref{eq:gain}.
The transfer term alone exceeds unity. The total gain $G\simeq2.31$ gives $F_A=G-1>0$ in the slow-feedback limit.
At the uniform-mobility cusp, the corresponding contributions at $\Delta=0.025$ are $0.432$, $-0.002$, and $0.570$ to the accuracy shown. They sum to unity. The change in the outer conditional moment supplies the largest contribution there.

For comparison, at $\kappa=7.4$ with outer dry friction ($v_c=2$), the intermediate root at $\g=0.161635$ has $A\simeq0.27463$, $p\simeq0.188$, $\eta_{\rm in}\simeq0.0258$, and $\eta_{\rm out}\simeq1.11$.
Using the same distortion step on the grid specified in Appendix~\ref{sec:num}, the three contributions are approximately $1.121$, $0.003$, and $-0.010$. Population transfer therefore also accounts for the instability at this state ($G\simeq1.11$).

%%%%%%%%%%%%%%%%%%%%%%%%%%%%%%
\subsection{Fold criterion in a two-state reduction}
\label{sec:twostate}
%%%%%%%%%%%%%%%%%%%%%%%%%%%%%%

At $v_c=2$ and $\g\simeq0.1616$, the three stationary states reported in Sec.~\ref{sec:symfeedback} lie nearly on a straight line in the $(p,\eta_{\rm sym})$ plane. To isolate the effect of population transfer, approximate the two conditional viscosities by constants $\eta_i$ and $\eta_i+\Delta\eta$, with $\eta_i,\Delta\eta>0$. Then
\begin{equation}
    \eta_{\rm sym}(p)=\eta_i+\Delta\eta\,p .
    \label{eq:twoeta}
\end{equation}
Let $k_+$ and $k_-$ be the transition rates into and out of the outer region. Assume their log ratio is $(A-A_*)/w$, where $A_*>0$ is the distortion at equal occupation and $w>0$ sets the width of the crossover. Neglecting explicit shear-rate dependence over this interval gives the stationary outer fraction
\begin{equation}
    P(A)=\frac{k_+}{k_++k_-}
        =\left[1+\exp\!\left(\frac{A_*-A}{w}\right)\right]^{-1}.
    \label{eq:populationlogistic}
\end{equation}
The driven occupation response sets the width $w$, which can differ from the bath temperature $T$.

Combining Eqs.~\eqref{eq:twoeta} and \eqref{eq:populationlogistic} with the feedback law gives $A=\kappa\g[\eta_i+\Delta\eta P(A)]$. The resulting stationary curve has two folds at positive shear rates if and only if
\begin{equation}
    \frac{A_*}{w}>2+4\frac{\eta_i}{\Delta\eta}.
    \label{eq:twocriterion}
\end{equation}
Thus a smaller viscosity contrast requires a sharper change of occupation with distortion. At equality the folds meet at $P=1/2$.
Appendix~\ref{app:twostate} derives Eq.~\eqref{eq:twocriterion} from the stationary curve~\eqref{eq:twocurve}. The negative trace and the determinant in Eq.~\eqref{eq:twodet} determine stability at fixed rate. In the two-state model, the low- and high-viscosity branches attract and the middle branch is a saddle for all positive population and feedback relaxation times.

With $A_*,w,\eta_i$, and $\Delta\eta$ fixed, changing $\kappa>0$ rescales the shear rates by $1/\kappa$. The finite $\kappa_c$ in Fig.~\ref{fig:kappascan} depends on the explicit shear-rate dependence of the full stationary response $E(A,\g)$.

%%%%%%%%%%%%%%%%%%%%%%%%%%%%%%
\section{High-viscosity branches in the harmonic model}
\label{sec:gauss}
%%%%%%%%%%%%%%%%%%%%%%%%%%%%%%

The two-state model produces a high-viscosity branch through population transfer. To examine whether a bound on the distortion can play a similar role in a single well, we consider the quadratic potential $U=k(x^2+y^2)/2-a xy$ with $k>0$ and $v_c=0$.
In the dimensionless variables of Appendix~\ref{sec:num}, we set $\mu=1$ and replace the bounded profile in Eq.~\eqref{eq:potential} by $r^2/2$.
We denote the coefficient of $-xy$ by $a$. It has units of stiffness when dimensions are restored. The couplings below refer to these scaled variables.

At fixed $a$ and $\g$, the drift matrix and its determinant are
\begin{equation}
    M=\begin{pmatrix}-k&\g+a\\ a&-k\end{pmatrix},\qquad
    d:=k^2-a(\g+a)>0 .
\end{equation}
Since $\operatorname{tr} M=-2k<0$, the process is confined for $d>0$.
Write $X=\langle x^2\rangle$, $Y=\langle y^2\rangle$, $C=\langle xy\rangle$, and $\Sigma=\left(\begin{smallmatrix}X&C\\C&Y\end{smallmatrix}\right)$.
These second moments obey $\dot\Sigma=M\Sigma+\Sigma M^{\mathsf T}+2T\mathbb I$, where $\mathbb I$ is the two-dimensional identity and $\mathsf T$ denotes transpose.
The equation remains exact when $a$ varies in time.
Since $b_x=-kx+(\g+a)y$, the instantaneous stress in Eq.~\eqref{eq:S_drag} is $S_{xy}(t)=kC(t)-a(t)Y(t)$.
Appendix~\ref{app:stability} gives the stress tensor and the stability analysis for this model.
In particular, $S_{xy}-S_{\rm sym}=aN_1/(2k)$, where $N_1$ is the first normal-stress difference [Appendix~\ref{app:stressmap}, Eq.~\eqref{eq:harmonic_stress_variables}].

For fixed $a$ and $\g$, the stationary density is a centered Gaussian with covariance $\Sigma$.
Setting $\dot\Sigma=0$ gives $kX=T+(\g+a)C$, $kY=T+aC$, and $2kC=aX+(\g+a)Y$. Eliminating $X$ and $Y$ from the last equation gives $2dC=T(\g+2a)$.
The stationary moments and drag stress are therefore
\begin{equation}
    \begin{gathered}
    C=\frac{T(\g+2a)}{2d},\\
    X=\frac{T+(\g+a)C}{k},\\
    Y=\frac{T+aC}{k},\\
    S(a,\g):=kC-aY=\frac{T\g(k^2+a^2)}{2k d}.
    \label{eq:gaussstress}
    \end{gathered}
\end{equation}
Equation~\eqref{eq:gaussstress} is exact throughout the confined domain. We use $S(a,\g)$ for stationary branches and $S_{xy}(t)$ for the dynamics at finite $\tau$.

%%%%%%%%%%%%%%%%%%%%%%%%%%%%%%
\subsection{Linear feedback}
%%%%%%%%%%%%%%%%%%%%%%%%%%%%%%
For linear feedback, $\tau\dot a=\kappa S_{xy}(t)-a$, so the stationary residual is $F(a;\g):=\kappa S(a,\g)-a$, with $S(a,\g)$ given by Eq.~\eqref{eq:gaussstress}.
Let $q=\kappa T/(2k)>0$. Substituting Eq.~\eqref{eq:gaussstress} into $a=\kappa S$ gives $a[k^2-a^2-a\g]=q\g(k^2+a^2)$.
Collecting the terms proportional to $\g$ yields the confined positive-rate branch
\begin{equation}
    \g(a)=\frac{a(k^2-a^2)}{(1+q)a^2+qk^2},\qquad 0<a<k.
    \label{eq:gausslin}
\end{equation}
With $D_L=(1+q)a^2+qk^2$,
\begin{equation}
    \g'(a)=\frac{qk^4-(1+4q)k^2a^2-(1+q)a^4}{D_L^2}.
\end{equation}
The numerator decreases strictly from a positive to a negative value as $a$ increases from zero to $k$. The unique fold is given explicitly by Eq.~\eqref{eq:linfold} in Appendix~\ref{app:harmoniccusp}.
To determine stability in the slow-feedback limit, note that $F_{\g}>0$ because
\begin{equation}
    \partial_{\g} S=\frac{T(k^2+a^2)(k^2-a^2)}{2k d^2}>0.
\end{equation}
Along $F(a;\g)=0$, the relation $F_a+F_{\g}\g'(a)=0$ makes the sign of $F_a$ opposite to that of $\g'(a)$.
Thus the low-viscosity branch attracts and the other branch repels [Fig.~\ref{fig:exact}(a)]. When the low-viscosity state disappears, there is no attracting high-viscosity state at the same imposed rate.

%%%%%%%%%%%%%%%%%%%%%%%%%%%%%%
\subsection{Saturating feedback}
%%%%%%%%%%%%%%%%%%%%%%%%%%%%%%
We now bound the distortion by choosing the feedback law
$\tau\dot a=a_m\tanh[\kappa S_{xy}(t)/a_m]-a$, with $0<a_m<k$.
Its small-stress limit agrees with linear feedback. We prescribe the saturation law and the bound $a_m$ phenomenologically.
For the stationary problem, the residual is $F(a;\g)=a_m\tanh[\kappa S(a,\g)/a_m]-a$. The saturation law is increasing in stress, so $F_{\g}>0$ on the confined branch. As in the linear case, positive-slope segments of $\g(a)$ attract in the slow-feedback limit.
With $H(a)=(a_m/\kappa)\operatorname{atanh}(a/a_m)$, the stationary condition $S=H(a)$ gives $2kH(a)[k^2-a^2-a\g]=T\g(k^2+a^2)$.
Its solution is
\begin{equation}
    \begin{gathered}
    \g(a)=\frac{2kH(a)(k^2-a^2)}{T(k^2+a^2)+2kaH(a)},\\
    S(a)=H(a),\\
    \eta(a)=\frac{H(a)}{\g(a)},\\
    0<a<a_m.
    \label{eq:gausssat}
    \end{gathered}
\end{equation}
\begin{figure}[htbp]
    \centering
    \includegraphics[width=\linewidth]{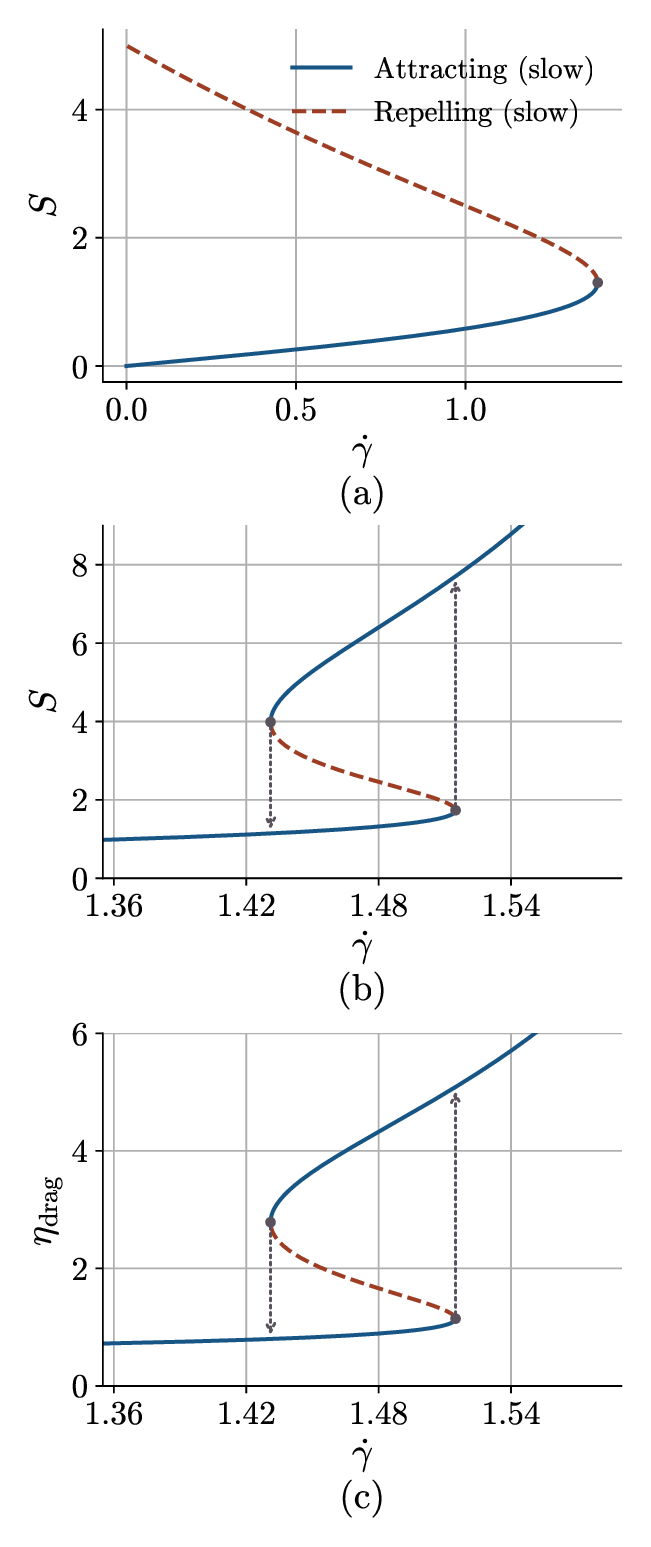}
    \caption{Exactly solvable harmonic comparison.
    (a) The original linear feedback law gives one fold and no attracting upper branch.
    (b,c) Smooth saturation gives two folds in the stress and viscosity curves.
    Solid and dashed curves denote attracting and repelling branches, respectively, in the slow-feedback limit. Dotted arrows indicate quasistatic jumps.
    Parameters are $k=T=1$, $\kappa=0.2$, and, in (b,c),
    $a_m=0.45$.}
    \label{fig:exact}
\end{figure}

In particular, $d=T(k^2-a^2)(k^2+a^2)/[T(k^2+a^2)+2kaH(a)]>0$ throughout this open branch.
Let $D_H=T(k^2+a^2)+2kaH$.
Differentiating Eq.~\eqref{eq:gausssat} and collecting powers of $H$ gives
\begin{align}
    \g'(a)&=\frac{2k\mathcal N_H}{D_H^2},\\
    \mathcal N_H&:=T(k^4-a^4)H'-4Tk^2aH
    -2k(k^2+a^2)H^2,\\
    H'&=\frac{1}{\kappa[1-(a/a_m)^2]}.
    \label{eq:gausssatslope}
\end{align}
The shear rate tends to zero as $a\to0$. As $a\to a_m$, $H$ diverges and $\g\to(k^2-a_m^2)/a_m$.
At this finite-rate endpoint, the confinement parameter $d$ tends to zero, and both the stationary stress and the covariance diverge.
For $k=T=1$, $\kappa=0.2$, and $a_m=0.45$, using $H^{\prime}$ from Eq.~\eqref{eq:gausssatslope} in $\mathcal N_H=0$ gives $a=0.29129$ and $0.42472$.
Their rates are $1.51487$ and $1.43100$.
At each fold rate, solving the same stationary relation for the other attracting root gives $a=0.44905$ on the upward sweep and $a=0.21067$ on the downward sweep.
Inserting the fold and landing amplitudes into $H(a)/\g$ gives $1.145\to5.087$ and $2.786\to0.798$, respectively.
Varying $\kappa$ at fixed $a_m$ gives the fold locus in Eq.~\eqref{eq:dstcuspqfold}. With $k=T=1$ and $a_m=0.45$, the folds coalesce at $\kappa_c\simeq0.27687$ and $\g_c\simeq1.28713$ (Appendix~\ref{app:harmoniccusp}).

Figures~\ref{fig:exact}(b) and \ref{fig:exact}(c) show the shear stress and viscosity, respectively, for saturating feedback.
The two folds enclose a rate interval with two attracting branches in the slow-feedback limit.
The arrows connect the state that disappears at each fold to the attracting state at the same imposed rate.

At $\g=1.47$, we can also test stability without assuming slow feedback.
Appendix~\ref{app:finiterate} linearizes the moment equations~\eqref{eq:harmonicmoments} coupled to the equation for $a(t)$. The Routh--Hurwitz test (Table~\ref{tab:rh}) shows that the two outer states are linearly stable and the middle state is unstable for every $\tau>0$ at this rate.
This result applies to the harmonic example at the stated parameters. Stability of the two-well model at finite $\tau$ requires a separate calculation.

%%%%%%%%%%%%%%%%%%%%%%%%%%%%%%
\section{Discussion}\label{sec:physical}
%%%%%%%%%%%%%%%%%%%%%%%%%%%%%%

At uniform mobility, how can the same imposed shear rate sustain two different viscosities?
For symmetric feedback, $\eta_{\rm sym}=\langle y^2\rangle/(2\mu)$ in a stationary state. The viscosity can therefore change substantially even if the mobility is fixed.
At $\kappa=7.4$ and $\g=0.20$, the outer occupation rises from $0.0185$ on the low-viscosity branch to $0.9945$ on the high-viscosity branch. The latter state has a transverse second moment nearly thirteen times as large.
Removing the dry-friction threshold widens the interval of bistability for both stress conventions at the parameters of Fig.~\ref{fig:uniform}.

The mechanism that dominates the response depends on where the stationary curve is probed.
On the intermediate branch at this rate, the population term in Eq.~\eqref{eq:gain} alone exceeds unity.
At the uniform-mobility cusp, transfer contributes about $43\%$ of the unit gain and the change in the outer conditional moment contributes about $57\%$, with a small negative contribution from the inner region.
The two-state criterion~\eqref{eq:twocriterion} isolates the effect of transfer. A quantitative description of the onset in Fig.~\ref{fig:kappascan} also requires the response within the outer region.

The harmonic example illustrates a separate requirement for a jump. Linear feedback produces a fold, yet there is no attracting state to receive the system when the initial branch disappears. Saturation supplies such a state for the parameters of Fig.~\ref{fig:exact}.
In both examples the separation of the fold rates vanishes as $|\kappa-\kappa_c|^{3/2}$ [Eq.~\eqref{eq:dstcuspwidth}].
The two folds occur locally for $\kappa>\kappa_c$ in the two-well example and for $\kappa<\kappa_c$ in the harmonic example at $a_m/k=0.45$.

These distinctions suggest how to test the proposed mechanism in a suspension.
In the Wyart--Cates picture, stress changes the fraction of frictional contacts and thus the distance to jamming (Appendix~\ref{sec:wc}).
In quenched--ignited inertial thickening, the stress enters the balance of fluctuation energy (Appendix~\ref{sec:inertial}).
Here the stress changes a configurational distribution at fixed bath temperature. Measurements that resolve the structural variable and the stress carried by different configurations could distinguish these mechanisms.

One candidate for $\bm r$ is the displacement of a tagged particle from the center of its cage.
Appendix~\ref{app:manybody} relates this coordinate to a many-particle suspension.
For fixed neighbor labels, the projection gives an exact marginal equation and, at equilibrium, a potential of mean force [Appendix~\ref{app:projection}, Eqs.~\eqref{eq:mbflux} and \eqref{eq:mbpmf}].
Under shear, the proposed closure assumes that a single component of cage anisotropy controls the distortion and relaxes toward a value proportional to the stress [Appendix~\ref{app:closure}, Eq.~\eqref{eq:mbmode}].
The resulting $\kappa=\lambda\chi_S$ depends on both the coupling of anisotropy to the potential and the response of anisotropy to stress. Establishing these couplings and identifying the one-body stress with the microscopic stress require independent tests.

In a particle-resolved simulation, one could first apply a controlled structural bias at fixed shear rate and measure the occupations and conditional stresses as the bias varies.
For example, varying a contact-activation threshold would probe the fraction of load-bearing contacts. An additive stress budget would then permit a decomposition analogous to Eq.~\eqref{eq:gain}. A fraction inferred solely from a viscosity fit cannot provide that test.
Stress partitioning by shear reversal~\cite{n93}, contact-force statistics~\cite{n138}, and measurements of normal-stress differences~\cite{n67,n133} provide independent constraints.

A direct test of the uniform-mobility mechanism would use overdamped particles with zero tangential contact friction and a bias coupled to cage structure.
One must also determine how the particle stress changes that same bias.
The product of the two responses gives the local gain. Unit gain is necessary for a fold. To establish hysteresis, one must locate regular folds on the self-consistent curve [Eq.~\eqref{eq:regularfold}] and verify that a second attracting state is accessible at the same rate.
Particle concentration, the contact law, and imposed normal loading provide independent controls. Existing constitutive descriptions account for pressure, frictional contacts, and deformation geometry~\cite{n135,n136,n137,n50}.

A rheometer may detect a transition before the homogeneous branch reaches its fold.
Structural evolution models predict oscillations under suitable loading and confinement~\cite{p16,p17}, and oscillations have been observed in a dilatant fluid~\cite{p18}.
Irregular rheology in frictional grains~\cite{p19}, stress localization~\cite{n94}, migration~\cite{n96}, propagating shear fronts~\cite{n68}, and vorticity bands with inhomogeneous normal stresses~\cite{n97,n19} illustrate the roles of spatial dynamics and boundary conditions.
Our two-well predictions concern homogeneous quasistatic sweeps in the slow-feedback limit. At finite feedback times, even the homogeneous problem requires the coupled stability test in Eqs.~\eqref{eq:coupled_mode} and \eqref{eq:fullsus}.

%%%%%%%%%%%%%%%%%%%%%%%%%%%%%%
\section{Conclusions}
\label{sec:conclusion}
%%%%%%%%%%%%%%%%%%%%%%%%%%%%%%
The overdamped two-well model exhibits a hysteretic viscosity jump even when the mobility is uniform and the dry-friction threshold vanishes. For feedback driven by either the drag shear stress or its symmetric part, two attracting flowing states coexist over a finite interval of imposed shear rates in the slow-feedback limit.

For symmetric feedback, the stationary viscosity is set by the transverse second moment. The gain decomposition separates transfer between wells from changes in the distribution within each region. Transfer dominates at the intermediate state studied well inside the bistable regime, whereas the change in the outer conditional moment makes the largest contribution at the cusp.
The two-state reduction gives the minimum occupation sensitivity required for two folds at a given viscosity contrast. The harmonic model demonstrates how saturation can stabilize a second flowing state even in a single well.

Whether this mechanism operates in an overdamped suspension of smooth particles remains open. A test requires independent measurements of how a structural bias changes the particle stress and how the stress in turn changes that bias.

%%%%%%%%%%%%%%%%%%%%%%%%%%%%%%
\section*{Acknowledgments}
%%%%%%%%%%%%%%%%%%%%%%%%%%%%%%
We thank Ryohei Seto for fruitful discussions.
This work was supported in part by JSPS KAKENHI (Grant Nos.~JP24K06974, JP24K07193, JP25K01063, and JP26K06960).

During the revision of this manuscript, the authors used ChatGPT (OpenAI, GPT-6.2 Sol and GPT-6.2 Astra) to assist with checking algebraic expressions and revising scientific explanations.
The authors verified the resulting expressions and reviewed and edited all adopted text.
The authors take full responsibility for the final manuscript.

%%%%%%%%%%%%%%%%%%%%%%%%%%%%%%
\section*{Author Contributions}
%%%%%%%%%%%%%%%%%%%%%%%%%%%%%%
H.H. conceived the study, performed the initial calculations, obtained the main results, and wrote the first draft of the manuscript.
S.T. verified the calculations, prepared the figures, and revised the manuscript.
M.R.K. verified the calculations, contributed additional results, and reviewed the manuscript.

%%%%%%%%%%%%%%%%%%%%%%%%%%%%%%
\section*{Conflict of Interest}
%%%%%%%%%%%%%%%%%%%%%%%%%%%%%%
The authors declare no conflicts of interest.

%%%%%%%%%%%%%%%%%%%%%%%%%%%%%%
\section*{Data Availability}
%%%%%%%%%%%%%%%%%%%%%%%%%%%%%%
Tables~\ref{tab:roots} and \ref{tab:kappafolds} give representative stationary states and fold rates. Appendix~\ref{sec:num} specifies the numerical scheme and the parameters for reproducing these calculations. Table~\ref{tab:rh} gives the stability coefficients for the harmonic comparison.

\newpage
%%%%%%%%%%%%%%%%%%%%%%%%%%%%%%
\appendix

%%%%%%%%%%%%%%%%%%%%%%%%%%%%%%
\section{Comparison with established thickening mechanisms}
\label{app:comparison}
%%%%%%%%%%%%%%%%%%%%%%%%%%%%%%
\subsection{Frictional shear thickening and the Wyart--Cates model}
\label{sec:wc}
%%%%%%%%%%%%%%%%%%%%%%%%%%%%%%

In dense hard-particle suspensions described by the frictional picture, the low-stress flowing branch is predominantly lubricated, and the high-stress branch carries more load through frictional contacts~\cite{p11,p9,p20}.
In the Wyart--Cates model~\cite{p20}, stress increases the fraction of frictional contacts, which lowers the jamming volume fraction and raises the viscosity.
The common feature of the two models is that loading increases the population of configurations associated with higher viscosity.
In the uniform-mobility calculation, the relevant population is the occupation of the outer well, and the viscosity contrast arises from differences in the spatial distribution at a single mobility.
The two mechanisms therefore admit a comparison at the level of their feedback gains.

The constitutive comparison can be made explicitly. Let $f_{\rm c}(\mathcal P)$ be the fraction of frictional contacts, and $\phi_0$ and $\phi_m$ the frictionless and frictional jamming volume fractions, with $\phi_m<\phi_0$.
Using the common exponent and prefactor of the minimal Wyart--Cates interpolation~\cite{p20}, write
\begin{align}
    \phi_J(f_{\rm c})&=(1-f_{\rm c})\phi_0+f_{\rm c}\phi_m,\\
    \phi_J-\phi&=C_v I_v^{1/2},\\
    \eta_n(\phi,f_{\rm c})&=\frac{\mathcal P}{\g}
    =\frac{\eta_s C_v^2}{(\phi_J-\phi)^2}.
    \label{eq:wceta}
\end{align}
Here $C_v>0$ is dimensionless.
The relation is used on the flowing side, $\phi<\phi_J$.
At fixed $\phi$, differentiating $\g(\mathcal P)=\mathcal P/\eta_n$ with $\eta_n$ from Eq.~\eqref{eq:wceta} gives
\begin{align}
    \frac{\dd\g}{\dd\mathcal P}
    &=\frac{1}{\eta_n}\bigl(1-G_{\rm WC}\bigr),\\
    G_{\rm WC}&=\mathcal P\,
       \frac{\partial\ln\eta_n}{\partial f_{\rm c}}
       \frac{\dd f_{\rm c}}{\dd\mathcal P}
    =\frac{2(\phi_0-\phi_m)\mathcal P}{\phi_J-\phi}
       \frac{\dd f_{\rm c}}{\dd\mathcal P}.
    \label{eq:wcgain}
\end{align}
With $\sigma/\mathcal P$ independent of $\mathcal P$ at fixed $\phi$, as in the simplest version of Ref.~\cite{p20}, the pressure and shear stress parameterize the same folds.
For the two-state model of Sec.~\ref{sec:twostate}, differentiating $\g(A)=A/[\kappa(\eta_i+\Delta\eta P(A))]$ gives
\begin{align}
    \frac{\dd\g}{\dd A}&=\frac{1-G_{\rm pop}}{\kappa[\eta_i+\Delta\eta P(A)]},\\
    G_{\rm pop}&=
    A\,\frac{\Delta\eta}{\eta_i+\Delta\eta P(A)}\,P'(A).
    \label{eq:popgain}
\end{align}
Both slope conditions express the balance between a unit increase in the loading variable on a logarithmic scale and the induced increase in the logarithm of viscosity.
The underlying sensitivities have different origins. The factor $(\phi_J-\phi)^{-1}$ in Eq.~\eqref{eq:wcgain} can amplify a modest contact response close to jamming.
The factor $\Delta\eta/(\eta_i+\Delta\eta P)$ in Eq.~\eqref{eq:popgain} is finite, so the transfer must be sufficiently sharp to reach the fold.
The analogy is with the Wyart--Cates hysteretic regime below $\phi_m$, where both branches can flow.
For $\phi>\phi_m$, the densely activated state can reach $\phi_J=\phi$ and arrest.
The present model prescribes no packing fraction or constraint network that could describe that regime.

Independent determinations of both factors in Eq.~\eqref{eq:wcgain} are important.
Normal force distributions inform the fraction of contacts activated at a given load~\cite{n138}.
The constraints may include rolling as well as sliding~\cite{n111}.
Tests with bidisperse particles show why a single unweighted contact fraction can be insufficient when different contact classes contribute differently to rheology~\cite{n117}.
Crossover scaling near frictionless and frictional jamming further identifies the role of anisotropy~\cite{ramaswamy2023}.
These results motivate testing the transfer contribution and changes within each population separately.
Brownian forces and stabilizing repulsion can jointly set the activation stress in colloidal suspensions~\cite{maribrownian2015}.
In our model, $T$ fixes positional diffusion, and the width $w$ in the two-state reduction must be obtained from the driven response.
Appendix~\ref{app:weak} shows why a Gibbs calculation for $w$ is generally unavailable.

%%%%%%%%%%%%%%%%%%%%%%%%%%%%%%
\subsection{Quenched--ignited transitions and inertial thickening}
\label{sec:inertial}
%%%%%%%%%%%%%%%%%%%%%%%%%%%%%%

In dilute gas--solid suspensions, quenched particles move approximately with the local fluid velocity, whereas ignited particles have much larger velocity fluctuations~\cite{p30,p32}.
For illustration, write $T_k=m\langle|\bm c|^2\rangle/3$ in three dimensions, where $\bm c$ is the peculiar velocity, and take linear drag with relaxation rate $\zeta$ and bath temperature $T_b$.
The dilute kinetic-energy balance in uniform shear is
\begin{equation}
    \frac32 n\dot T_k
    =-\g P^k_{xy}-3n\zeta(T_k-T_b)-\mathcal D_{\rm coll}.
    \label{eq:kineticenergy}
\end{equation}
Here $P^k_{xy}=mn\langle c_xc_y\rangle$ is the kinetic momentum flux in the pressure-tensor convention, $n$ is number density, and $\mathcal D_{\rm coll}\ge0$ is inelastic energy loss per unit volume and time.
Between collisions the peculiar velocity obeys
\begin{equation}
    \dd\bm c=(-\g c_y\bm e_x-\zeta\bm c)\,\dd t
    +\sqrt{2\zeta T_b/m}\,\dd\bm W ,
\end{equation}
where $\bm W$ is a three-component Wiener process.
For the mean of $m|\bm c|^2/2$, the streaming term gives $-m\g\langle c_xc_y\rangle$ per particle, drag gives $-m\zeta\langle|\bm c|^2\rangle=-3\zeta T_k$, and the It\^o correction gives $3\zeta T_b$.
Adding the collision moment and multiplying by $n$ recovers Eq.~\eqref{eq:kineticenergy}~\cite{hayakawa2019}. Elastic collisions conserve fluctuation energy but redistribute the moments entering $P^k_{xy}$.
Equations for the anisotropic velocity moments are therefore needed even when $\mathcal D_{\rm coll}=0$.
At moderate density the Enskog theory includes collisional transfer in the stress and collision integrals~\cite{p34,p35,takadaenskog2020}.
The resulting rheological jump can persist for frictionless soft particles~\cite{takadahara2022}.

At $s=1$ the present jump also persists without contact friction, but the bath temperature is fixed and there is no kinetic-energy balance in the overdamped dynamics.
The changing second moment in Eq.~\eqref{eq:uniformstress} measures particle position.
In the inertial problem $T_k$ can parameterize the stationary kinetic-theory curve, much as $A$ parameterizes Fig.~\ref{fig:branches}.
The rate at which shear injects fluctuation energy depends on the stress, which in turn depends on $T_k$ and the anisotropic moments.
Our fixed bath temperature $T$ supplies no dynamical energy variable.
The feedback in Eq.~\eqref{eq:system} acts through the potential and changes $\langle y^2\rangle$, a positional moment.
Accordingly, a jump in viscosity can be used to locate a change of branch, while measurements of $T_k$, the distribution of particle stresses and the structural populations are needed to distinguish the mechanisms.

There are also viscous-to-inertial crossovers in dense suspensions where neither a quenched--ignited bifurcation nor the particular configurational feedback studied here follows from the observation of thickening alone~\cite{n75,n91}.
Softness introduces another shear-rate scale and can change the sequence of shear-thinning and shear-thickening regimes~\cite{p46}.
The crossover between overdamped and inertial granular rheology~\cite{n89,n35} and the effects of cohesion on dilute granular constitutive curves~\cite{p55} illustrate why the relevant loss and stress mechanisms must be determined for each material.

%%%%%%%%%%%%%%%%%%%%%%%%%%%%%%
\section{Parameters and numerical reproducibility}
\label{sec:num}
%%%%%%%%%%%%%%%%%%%%%%%%%%%%%%
Lengths, energies, and times are in units of the barrier radius, the inner spring constant times the square of that radius, and the inverse inner spring relaxation rate.
We set $\mu=1$, $T=0.05$, and $v_c=2$ for the dry-friction benchmark.
Both the inner and outer pieces of $V_0$ contain the quadratic term $r^2/2$.
The radial curvatures at the inner minimum $r=0$ and the outer minimum $r=\alpha=1.2$ are $V_0''(0)=1$ and $V_0''(\alpha)=2$, respectively.
To specify the radial potential used in the two-well results, let $r_-=\sqrt{0.6}$ and $r_+=\sqrt{2.94/2.5}$. Then
\begin{equation}
    \begin{gathered}
    V_0(r)=
    \begin{cases}
        r^2/2,&r<r_-,\\
        -0.75r^2+1.5\log r+c_m,&r_-\le r<r_+,\\
        r^2/2-1.44\log r+c_o,&r\ge r_+,
    \end{cases}\\
    c_m=0.75-1.5\log r_-,\quad
    c_o=c_m-1.25r_+^2+2.94\log r_+.
    \label{eq:V0}
    \end{gathered}
\end{equation}
Both $V_0$ and its first derivative are continuous at $r_-$ and $r_+$.

For a face with coordinate $\xi$ pointing from left to right, approximate the drift by its face value $b_n$ and solve $b_n f-D\partial_\xi f=J$ with constant $J$ between the adjacent cell centers.
Multiplication by $e^{-b_n\xi/D}$ and integration over their separation $\Delta$ gives
\begin{equation}
    J=\frac{D}{\Delta}\bigl[B(-u)f_L-B(u)f_R\bigr],
    \qquad u=b_n\Delta/D.
    \label{eq:sgflux}
\end{equation}
Here $f_L,f_R$ are the cell densities and $B(u)=u/(e^u-1)$, with $B(0)=1$.
This is the conservative Scharfetter--Gummel flux.
Opposite signs for the two cells preserve total probability.
The flux is set to zero on reflecting exterior faces.
On a finite reflecting domain $\Omega$, integration by parts gives the stationary symmetric stress
\begin{equation}
    S_{\rm sym}^{\Omega}
    = \frac{\g}{2\mu}\langle y^2\rangle_\Omega
    - \frac{D}{2\mu}\int_{\partial\Omega}
    f_{\rm st}\,\partial_n(xy)\,\mathrm{d}s ,
    \label{eq:wall}
\end{equation}
where $\partial_n$ denotes the outward normal derivative.
We use the first term in the continuation, as in Eq.~\eqref{eq:symmoment}.
For uniform mobility, estimates from the cells adjacent to the reflecting boundary give a negligible correction at the intermediate state at $\g=0.20$ and near the cusp.
For a square grid the transition rates between adjacent cells are $(D/\Delta^2)B(-u)$ and $(D/\Delta^2)B(u)$.
Setting the diagonal entries to minus the sum of the outgoing rates gives the column-conservative generator $K$.
We solve $K\bm\pi=0$ by fixing one component, solving the remaining linear equations, and normalizing $\sum_i\pi_i=1$.
The occupation and stresses are evaluated by cell-center sums.
For the drag stress in Eq.~\eqref{eq:S_drag}, we use the drift at the cell centers.
At $r=1$ both the density and the normal probability flux are continuous because the diffusivity is the same on both sides and there is no interfacial source.
The $v_c=2$ calculation uses spacings $0.047$ and $0.032$, enlarging the box on the finer grid. The fine-grid half-widths are approximately $7.5$ in $x$ and $5.35$ in $y$ near the upward fold.
The dry-friction gain decomposition in Sec.~\ref{sec:gain} can be reproduced on a $469\times335$ cell-centered grid with $\Delta=0.032$ and the origin at the central cell center. The reflecting faces lie at $x=\pm7.504$ and $y=\pm5.360$. Assign cells to the outer region when their centers satisfy $r>1$.
The high-viscosity branch values change by about $6\%$ on refinement. The extra digits in Table~\ref{tab:roots} identify roots on the specified grid.
For $s=1$, the reflecting box has half-widths approximately $3.45+0.9\g$ and $2.85$. Refining $\Delta$ from $0.040$ (curves) to $0.025$ (reported folds) shifts each fold rate by less than $1.4\times10^{-4}$.
At $\g=0.20$ the three states in Sec.~\ref{sec:uniform} can be reproduced on a $243\times191$ grid with $\Delta=0.030$ and the gain decomposition in Sec.~\ref{sec:gain} on a $291\times229$ grid with $\Delta=0.025$. Both grids have a cell centered at the origin. For the regional sums we include centers on $r=1$ in the inner region.
Shifting the grid by half a cell in both directions changes which cells contribute to each region. For example, on a $290\times228$ grid at the same $\Delta=0.025$, the three contributions at the intermediate root are $2.1040$, $0.0079$, and $0.1996$. The total gain changes by less than $10^{-4}$.

For the uniform-mobility scan we used a fixed reflecting rectangle with half-widths $(5.6,3.0)$ and grid spacing $\Delta=0.035$.
Each stress evaluation involved a new stationary solve.
Centered distortion differences of step $10^{-3}$ gave $E_A$ and $E_{AA}$.
At the cusp we solved $AE_A-E=E_{AA}=0$ and recovered $\kappa$ from self-consistency.
On grids of spacing $0.050$ and $0.035$ we found $(\kappa_c,\g_c)=(1.0752,1.8684)$ and $(1.0741,1.8742)$.
Enlarging the nominal half-widths to $(6.3,3.3)$ and refining to $\Delta=0.025$ gave $(1.0737,1.8765)$. The critical parameters and gain decomposition at this resolution can be reproduced on a $505\times265$ grid with a cell centered at the origin.
On the latter grid, evaluation near the reported cusp gives $F_{\g}\simeq0.0619$, $F_{AAA}\simeq-50.2$, and $F_{\g}F_{A\kappa}-F_{\kappa}F_{A\g}\simeq0.0569$.
Equation~\eqref{eq:dstcuspderiv} then gives $g_{A\kappa}\simeq-14.8$ and $g_{AAA}\simeq812$.
In particular, $-2g_{A\kappa}/g_{AAA}\simeq0.0366>0$, so the two local folds occur on the $\kappa>\kappa_c$ side.
The dry-friction scan used half-widths $(8.0,5.6)$. Its regular fold rates in Table~\ref{tab:kappafolds} use distortion differences of $10^{-3}$.
The derivative of the subcritical viscosity quoted in Sec.~\ref{sec:kappa} uses rates $1.65\pm0.001$, solving self-consistency at both rates.

%%%%%%%%%%%%%%%%%%%%%%%%%%%%%%
\section{Stationary limits and weak-field response}
\label{app:weak}
%%%%%%%%%%%%%%%%%%%%%%%%%%%%%%
\subsection{Exact limits and the obstruction to a Gibbs solution}
\label{app:limits}
%%%%%%%%%%%%%%%%%%%%%%%%%%%%%%
At $\g=0$ and $v_c=0$, the exact stationary density at fixed $A$ is proportional to $e^{-U_\mathrm{A}/T}$.
Angular integration with the modified Bessel function $I_0(u)=(2\pi)^{-1}\int_0^{2\pi}e^{u\cos\theta}\dd\theta$ gives
\begin{equation}
 \pout=
 \frac{\int_1^\infty r e^{-V_0/T}I_0(Ah/T)\,\dd r}
 {\int_0^\infty r e^{-V_0/T}I_0(Ah/T)\,\dd r}.
 \label{eq:bessel}
\end{equation}
If $A=\g=0$ but $v_c>0$, the drift is radial. Write $b_r=-\mu W'(r)$ with $W'=V_0'$ inside and $W'=\operatorname{sgn}(V_0')[|V_0'|-v_c/\mu]_+$ outside. Then $f_0\propto e^{-W/T}$ exactly.
At $v_c=2$ the effective potential is flat from $r=1$ to $r\simeq2.562$, so the outer state extends over a broad annulus.

With $A\ne0$ and $v_c>0$, zero shear does not in general restore detailed balance for the clipped dynamics. On a sliding patch, $s=1-v_c/(\mu|\nabla U_\mathrm{A}|)$, so the drift has curl $-\mu\nabla s\times\nabla U_\mathrm{A}$.
This curl is generally nonzero. Where $h=1$, for instance at $\theta=0$ and sufficiently large $r$, $|\nabla U_\mathrm{A}|$ varies with $r$, but $\nabla U_\mathrm{A}$ has a nonzero angular component.
Hence $D\nabla\log f=\bm b$ cannot hold there and the Gibbs quadrature~\eqref{eq:bessel} does not extend to the clipped model.
At finite shear, even without clipping, the shear drift has nonzero curl.
Without detailed balance, the equilibrium transformation is not a route to a separable, self-adjoint Schr\"odinger problem.
An angular Fourier expansion generally couples infinitely many modes. The factor $\sin 2\theta$ shifts the angular index by two, and clipping introduces further harmonics.
No closed-form solution for the finite-$A$, finite-rate benchmark is established here.

%%%%%%%%%%%%%%%%%%%%%%%%%%%%%%
\subsection{Linear radial boundary-value problems}
\label{app:radial}
%%%%%%%%%%%%%%%%%%%%%%%%%%%%%%
Expand around $A=\g=0$ at fixed $v_c$, using the exact radial $f_0$ above. Write the density to first order as
\begin{equation}
    f=f_0[1+(\g u_\gamma(r)+A u_A(r))\sin 2\theta]+o(|\g|+|A|).
\end{equation}
The first variation of the clipped drift has radial and tangential multipliers $m_r$ and $m_t$.
For $v_c=0$ both equal one everywhere, including at points where $V_0'=0$.
For $v_c>0$ both equal one inside $r=1$. Outside, let $w=\mu|V_0'|$.
On sliding patches ($w>v_c$), $m_r=1$ and $m_t=1-v_c/w$. In sticking regions ($w<v_c$), both vanish.
At the yield fronts, we match the density and normal flux, allowing $u_i'$ to jump.

For forcing $i=\gamma,A$, let $B_i$ be the coefficient of $\sin 2\theta$ in the radial drift variation and $B_i^{\theta}$ the coefficient of $\cos 2\theta$ in the tangential drift variation.
Differentiating Eqs.~\eqref{eq:potential}--\eqref{eq:clip} gives
\begin{equation}
    \begin{gathered}
    (B_\gamma,B_\gamma^{\theta})=(rm_r/2,rm_t/2),\\
    (B_A,B_A^{\theta})=(\mu m_r h',2\mu m_t h/r).
    \end{gathered}
\end{equation}
The constant-in-angle tangential part of the shear drift contributes no first-order divergence.
Since $\bm b^{(0)} f_0=D\nabla f_0$, the terms proportional to $\nabla f_0$ cancel when the flux is linearized.
The radial and tangential terms with angular index two are
\begin{align}
    J_{r,i}&=f_0(B_i-Du_i')\sin2\theta,\\
    J_{\theta,i}&=f_0(B_i^{\theta}-2D u_i/r)\cos2\theta .
\end{align}
Inserting these into $\partial_r(rJ_{r,i})+\partial_\theta J_{\theta,i}=0$ gives
\begin{equation}
    \big[r f_0(Du_i'-B_i)\big]'-\frac{4Df_0}{r}u_i=-2 f_0 B_i^{\theta}.
    \label{eq:response}
\end{equation}
We select the regular $m=2$ solution at the origin, match $u_i$ and $r f_0(Du_i'-B_i)$ across each interface, and require integrability and vanishing flux at infinity.
The weak-field problem thus reduces to two scalar linear boundary-value problems.
As a check, at $v_c=0$ it gives $u_A=h/T$ and $u_\gamma=r^2/(4D)$, as required by the Gibbs perturbation and the conservative part of simple shear.

One can calculate the linear drag viscosity without solving Eq.~\eqref{eq:response}.
At $A=0$, the exact steady $xy$ moment gives $\etad=\langle(2-s)y^2\rangle/(2\mu)$ for $\g\ne0$. Let $s_0(r)$ be the radial clipping factor at $A=\g=0$.
Integrating $y^2=r^2\sin^2\theta$ against $f_0\propto e^{-W/T}$ gives
\begin{equation}
    \etad(0)=\frac{1}{4\mu}
    \frac{\int_0^\infty r^3(2-s_0)e^{-W/T}\,\dd r}
    {\int_0^\infty r e^{-W/T}\,\dd r},
    \label{eq:linearvisc}
\end{equation}
which evaluates to $0.0948$ for the benchmark.
At $\g=0$ the dynamics is invariant under $x\leftrightarrow y$ at fixed $A$. Uniqueness of the stationary density then implies $\langle y b_x\rangle=\langle x b_y\rangle$. The stationary $xy$ moment sets their sum to zero, so $\Sdrag=0$.
To first order the feedback therefore gives $A=\kappa\etad(0)\g$, which has no fold. Locating the folds requires the finite-amplitude sensitivity $\partial_A S_{\rm st}(A;\g)$.
In particular $A/T\simeq3.5$ already at the upward fold. A small-$A/T$ expansion cannot be extrapolated there without an independent check.

For completeness, the stationary moment identity at nonzero $A$ is
\begin{equation}
    \Sdrag=\frac{\g}{2\mu}\left\langle (2-s)y^2\right\rangle
    -\frac12\left\langle s\,
    \partial_\theta U_\mathrm{A}\right\rangle .
    \label{eq:stationarydrag}
\end{equation}
Here $\partial_\theta$ denotes differentiation with respect to the polar angle.
The torque term contributes to the drag stress. Section~\ref{sec:symfeedback} examines feedback driven by the symmetric stress.

%%%%%%%%%%%%%%%%%%%%%%%%%%%%%%
\section{Critical shear rates and coalescence of the folds}
\label{app:dstcusp}
%%%%%%%%%%%%%%%%%%%%%%%%%%%%%%
\subsection{Critical point of the two-well model}
\label{app:critical}
%%%%%%%%%%%%%%%%%%%%%%%%%%%%%%
For the symmetric-stress closure, let $E(A,\g)=\langle y^2\rangle_{\rm st}/(2\mu)$ at fixed trial $A$ and imposed $\g$.
The stationary equation is $F(A;\g,\kappa)=\kappa\g E(A,\g)-A=0$.
At a cusp, where two regular folds merge, $F=F_A=F_{AA}=0$.
Since $F_A=\kappa\g E_A-1$ and $F_{AA}=\kappa\g E_{AA}$, eliminating $\kappa$ gives
\begin{equation}
    \left.
    \begin{aligned}
    AE_A-E&=0,\\
    E_{AA}&=0
    \end{aligned}
    \right\}\quad\text{at }(A_c,\g_c).
    \label{eq:dstcuspcrit}
\end{equation}
The coupling follows from $\kappa_c=A_c/[\g_c E(A_c,\g_c)]$.
Here the derivatives in $A$ are taken at fixed $\g$.
For the two-well potential, the evaluation of $E$ and its derivatives requires the finite-rate stationary Smoluchowski solution.
We solve Eq.~\eqref{eq:dstcuspcrit} numerically using the procedure in Appendix~\ref{sec:num}.
A rate-independent approximation $E=E(A)$ would instead yield $\g=A/[\kappa E(A)]$.
Varying $\kappa$ in that approximation rescales the entire shear-rate axis and preserves the fold locations in $A$.

%%%%%%%%%%%%%%%%%%%%%%%%%%%%%%
\subsection{Local scaling of the fold separation}
\label{app:scaling}
%%%%%%%%%%%%%%%%%%%%%%%%%%%%%%

Suppose that $F$ is smooth near the cusp and $F_{\g}\ne0$.
The stationary curve then has a local representation $\g=g(A,\kappa)$.
Implicit differentiation gives $g_A=-F_A/F_{\g}$, so that the cusp conditions imply $g_A=g_{AA}=0$.
Writing $x=A-A_c$ and $\delta\kappa=\kappa-\kappa_c$ gives
\begin{align}
    \g={}&\g_c+g_\kappa\delta\kappa
    +g_{A\kappa}x\delta\kappa
    +\tfrac16g_{AAA}x^3 \notag\\
    &+O\!\left((\delta\kappa)^2+x^2|\delta\kappa|+x^4\right).
    \label{eq:dstcuspexp}
\end{align}
All Taylor coefficients are evaluated at the cusp.
For a nondegenerate cusp, $g_{AAA}$ and $g_{A\kappa}$ are nonzero.
The fold condition $g_A=0$ gives
\begin{equation}
    x_\pm
    =\pm\sqrt{-\frac{2g_{A\kappa}}{g_{AAA}}\delta\kappa}
    +O(|\delta\kappa|),
\end{equation}
on the side where the radicand is positive.
The linear shift $g_\kappa\delta\kappa$ cancels in the difference of the two fold rates.
Using $g_{A\kappa}\delta\kappa\simeq-g_{AAA}x_\pm^2/2$ in Eq.~\eqref{eq:dstcuspexp} gives
\begin{equation}
    \begin{gathered}
    \Delta\g=C_{\rm f}|\delta\kappa|^{3/2}
    +O((\delta\kappa)^2),\\
    C_{\rm f}=\frac{2^{5/2}|g_{A\kappa}|^{3/2}}{3|g_{AAA}|^{1/2}}.
    \label{eq:dstcuspwidth}
    \end{gathered}
\end{equation}
Here $\Delta\g$ is the positive difference between the two fold rates.
The coefficients can be obtained directly from the stationary residual using
\begin{equation}
    g_{AAA}=-\frac{F_{AAA}}{F_{\g}},\qquad
    g_{A\kappa}=-\frac{F_{A\kappa}F_{\g}-F_{A\g}F_\kappa}{F_{\g}^{\,2}} .
    \label{eq:dstcuspderiv}
\end{equation}
The derivatives in Eq.~\eqref{eq:dstcuspderiv} are evaluated at fixed values of the other arguments of $F$.
These identities follow by differentiating
$F(A;g(A,\kappa),\kappa)=0$ and using $g_A=g_{AA}=0$ at the cusp.

For the two-well model at uniform mobility, the calculation on the grid with spacing $\Delta=0.035$ gives $C_{\rm f}\simeq3.77$.
On the same grid, the directly computed ratio $\Delta\g/(\kappa-\kappa_c)^{3/2}$ is $3.34$, $3.59$, and $3.71$ at $\kappa=1.100$, $1.085$, and $1.078$, respectively.
These values approach the predicted coefficient as $\kappa$ decreases toward $\kappa_c$.

%%%%%%%%%%%%%%%%%%%%%%%%%%%%%%
\subsection{Exactly solvable harmonic comparison}
\label{app:harmoniccusp}
%%%%%%%%%%%%%%%%%%%%%%%%%%%%%%

In the harmonic model, the stationary covariance and the drag stress are explicit at finite shear [Eq.~\eqref{eq:gaussstress}].
For linear feedback, set $q=\kappa T/(2k)$. The single positive fold of Eq.~\eqref{eq:gausslin} has $a_{\rm f}=k\sqrt{z_{\rm f}}$, where
\begin{equation}
    z_{\rm f}=\frac{2q}{1+4q+\sqrt{(1+4q)^2+4q(1+q)}} .
    \label{eq:linfold}
\end{equation}
This is the positive root of $(1+q)z^2+(1+4q)z-q=0$.
Substituting $a_{\rm f}$ in Eq.~\eqref{eq:gausslin} gives its shear rate in closed form.

For saturating feedback, let $u=a/k$, $m=a_m/k$ and $L(u)=\operatorname{atanh}(u/m)$, with $0<u<m<1$.
Equation~\eqref{eq:gausssat} becomes
\begin{equation}
    \frac{\g(u;q)}{k}=
    \frac{mL(u)(1-u^2)}{q(1+u^2)+muL(u)} .
    \label{eq:dstcuspgauss}
\end{equation}
The condition $\partial_u\g=0$ is linear in $q$, yielding the fold locus
\begin{equation}
    q_{\rm f}(u)=\frac{m(1+u^2)L(u)^2}
    {(1-u^4)L'(u)-4uL(u)}.
    \label{eq:dstcuspqfold}
\end{equation}
Here $L'(u)=m/(m^2-u^2)$.
The physical folds are the intersections of this locus with a fixed positive $q$.
At their coalescence, $q_{\rm f}'(u_c)=0$, with $q_c=q_{\rm f}(u_c)$ and $\g_c=\g(u_c;q_c)$.
Thus the exact stationary solution reduces the determination of the cusp to a scalar transcendental root search.

For $k=T=1$ and $a_m=0.45$, the fold locus has a nondegenerate local maximum at $u_c\simeq0.373718$.
The critical values are $\kappa_c\simeq0.276867$ and $\g_c\simeq1.287134$.
The two folds near this cusp lie on the $\kappa<\kappa_c$ side.
Evaluating the derivatives of the explicit curve in Eq.~\eqref{eq:dstcuspgauss}, with $a$ in place of $A$ in Eq.~\eqref{eq:dstcuspwidth}, gives $C_{\rm f}\simeq2.75065$.
The absolute value in Eq.~\eqref{eq:dstcuspwidth} applies to either orientation of the cusp in $\kappa$.

%%%%%%%%%%%%%%%%%%%%%%%%%%%%%%
\section{Fold criterion and stability of the two-state model}
\label{app:twostate}

For effective rates $k_+$ and $k_-$ at fixed distortion, the outer occupation obeys $\dot p=k_+(1-p)-k_-p$.
Writing $P(A)$ as in Eq.~\eqref{eq:populationlogistic} and approximating the sum $k_++k_-$ by a constant $1/t_p$ gives
\begin{equation}
    \begin{aligned}
       t_p\dot p &= P(A)-p,\\
       \tau\dot A &= \kappa\g(\eta_i+\Delta\eta\,p)-A .
    \end{aligned}
    \label{eq:twostate}
\end{equation}
Here $t_p>0$ and $\tau>0$ are the relaxation times for population transfer and for the distortion, respectively.
Setting both time derivatives in Eq.~\eqref{eq:twostate} to zero gives
\begin{equation}
    \begin{gathered}
    A(p)=A_*+w\log\frac{p}{1-p},\\
    \g(p)=\frac{A(p)}{\kappa(\eta_i+\Delta\eta\,p)},\\
    S_{\rm sym}(p)=\frac{A(p)}{\kappa},\\
    P(0)<p<1.
    \label{eq:twocurve}
    \end{gathered}
\end{equation}
For brevity, write $E_2(p)=\eta_i+\Delta\eta p$ for the viscosity in Eq.~\eqref{eq:twoeta}.
Differentiation of the stationary curve gives
\begin{align}
    A'(p)&=\frac{w}{p(1-p)},\\
    \g'(p)&=\frac{N(p)}{\kappa E_2(p)^2},\\
    N(p)&=\frac{wE_2(p)}{p(1-p)}-\Delta\eta A(p),\\
    N'(p)&=\frac{w E_2(p)(2p-1)}{p^2(1-p)^2}.
\end{align}
The terms $w\Delta\eta/[p(1-p)]$ and $-\Delta\eta A'(p)$ cancel in $N'$. At $p=P(0)$, $A=0$ and $N>0$.
As $p\to1$, the positive pole dominates the logarithm in $A(p)$.
Since $P(0)<1/2$, $N$ has one minimum, at $p=1/2$, where $N=4w(\eta_i+\Delta\eta/2)-\Delta\eta A_*$.
The minimum is negative precisely when Eq.~\eqref{eq:twocriterion} holds, giving two simple zeros of $N$ and hence two folds.
At equality in Eq.~\eqref{eq:twocriterion}, the two folds merge at $p=1/2$ and $\g=4w/(\kappa\Delta\eta)$.
Since $N''(1/2)=32w E_2(1/2)>0$, the stationary curve then has a nonzero cubic derivative.

At fixed $\g$, the linearization in $(\delta p,\delta A)$ is
\begin{equation}
    J_2=\begin{pmatrix}
    -1/t_p & P'(A)/t_p\\
    \kappa\g\Delta\eta/\tau & -1/\tau
    \end{pmatrix}.
\end{equation}
Its trace is $-1/t_p-1/\tau$. Its determinant is
\begin{align}
    \det J_2&=\frac{1-\kappa\g\Delta\eta P'(A)}{t_p\tau}
    =\frac{1}{t_p\tau}\frac{N(p)}{E_2(p)A'(p)}.
    \label{eq:twodet}
\end{align}
The second equality uses $P'(A)=1/A'(p)$ at $p=P(A)$ and the stationary equation for $\g$.
Since $E_2>0$ and $A'>0$, the positive-slope branches attract and the negative-slope branch is a saddle for every $t_p,\tau>0$ in this reduction.
The full Smoluchowski dynamics has additional relaxation modes.

%%%%%%%%%%%%%%%%%%%%%%%%%%%%%%
\section{Harmonic stress variables and stability at finite feedback times}
\label{app:stability}
%%%%%%%%%%%%%%%%%%%%%%%%%%%%%%
\subsection{Drag virial, normal-stress difference, and shear stress}
\label{app:stressmap}
%%%%%%%%%%%%%%%%%%%%%%%%%%%%%%
For the harmonic model, using the same force-first drag convention as for $S$ in Eq.~\eqref{eq:gaussstress}, the instantaneous particle tensor is $S_{ij}=\langle(\partial_i U)r_j\rangle$, or
\begin{equation}
    (S_{ij})=
    \begin{pmatrix}
    kX-aC & kC-aY\\
    kC-aX & kY-aC
    \end{pmatrix}.
    \label{eq:harmonic_stress_tensor}
\end{equation}
Write $R=X+Y$ and $Q=X-Y$.
The mean diagonal component $\Pi=(S_{xx}+S_{yy})/2$, the first normal-stress difference $N_1=S_{xx}-S_{yy}$, and the symmetric shear component $S_{\rm sym}=(S_{xy}+S_{yx})/2$ are
\begin{equation}
    \begin{gathered}
    \Pi=kR/2-aC,\\
    N_1=kQ,\\
    S_{\rm sym}=kC-aR/2,\\
    S=S_{xy}=S_{\rm sym}+\frac{aN_1}{2k}.
    \label{eq:harmonic_stress_variables}
    \end{gathered}
\end{equation}
Here $\Pi$ is a pressure-like particle drag virial in the convention of Eq.~\eqref{eq:harmonic_stress_tensor}, not the total suspension pressure.
For example, the usual Brownian configurational tensor subtracts $T\mathbb I$ per particle, shifting $\Pi$ by $-T$ but leaving $N_1$ and $S_{\rm sym}$ unchanged.
At $a=0$, $R/2,Q,C$ are proportional to the three stress variables.
At nonzero $a$ the pressure-like and shear moments mix. For $|a|<k$ the transformation is invertible at any given $a$:
\begin{equation}
    \begin{gathered}
    R=\frac{2(k\Pi+a S_{\rm sym})}{k^2-a^2},\\
    Q=\frac{N_1}{k},\\
    C=\frac{a\Pi+k S_{\rm sym}}{k^2-a^2}.
    \label{eq:harmonic_stress_inverse}
    \end{gathered}
\end{equation}

%%%%%%%%%%%%%%%%%%%%%%%%%%%%%%
\subsection{Stability at fixed shear rate}
\label{app:finiterate}
%%%%%%%%%%%%%%%%%%%%%%%%%%%%%%
Even for time-dependent $a$, the exact second-moment equations are
\begin{equation}
    \begin{gathered}
    \dot X=-2kX+2(\g+a)C+2T,\\
    \dot Y=-2kY+2aC+2T,\\
    \dot C=-2kC+aX+(\g+a)Y .
    \label{eq:harmonicmoments}
    \end{gathered}
\end{equation}
Transforming to the stress variables gives
\begin{align}
    \dot\Pi
    &=-2k\Pi+(\g+2a)S_{\rm sym}
    +\frac{a\g}{2k}N_1+2kT-\dot a\,C,
    \label{eq:Pi_dynamics}\\
    %%%
    \dot N_1
    &=-2k N_1+2k\g C,\\
    %%%
    \dot S_{\rm sym}
    &=-2kS_{\rm sym}+(\g+2a)\Pi
    -\frac{\g}{2}N_1-2aT-\dot a\,R/2 .
    \label{eq:harmonic_stress_dynamics}
\end{align}
On the right, $R,C$ are given by Eq.~\eqref{eq:harmonic_stress_inverse}.
At fixed $a$, Eqs.~\eqref{eq:Pi_dynamics}--\eqref{eq:harmonic_stress_dynamics} form a closed system for the three stresses.
At finite $\tau$, the evolution equation for $a(t)$ couples to the instantaneous $S_{xy}$ in Eq.~\eqref{eq:harmonic_stress_variables}. This yields a closed system of four equations.
We linearize the equivalent system in $(X,Y,C,a)$ about each stationary root of the saturating feedback law. The second-moment equations hold for any initial density with finite second moments.
The growth rates $z$ are the zeros of the determinant
\begin{equation}
    \begin{gathered}
    \det\begin{pmatrix}
    z+2k&0&-2(\g+a)&-2C\\
    0&z+2k&-2a&-2C\\
    -a&-(\g+a)&z+2k&-(X+Y)\\
    0&\ell a&-\ell k&\tau z+1+\ell Y
    \end{pmatrix},\\
    \ell=\kappa[1-(a/a_m)^2].
    \label{eq:gaussrh}
    \end{gathered}
\end{equation}
\begin{table}[htbp]
    \centering
    \caption{Quartic Routh--Hurwitz test at $\g=1.47$, with $k=T=1$, $\kappa=0.2$, and $a_m=0.45$.
    Each row gives the coefficients of the indicated polynomial in ascending powers of $\tau$.
    The middle root is unstable because $c_0<0$.}
    \label{tab:rh}
    \begin{tabular}{lrrrr}
    \toprule
     & $1$ & $\tau$ & $\tau^2$ & $\tau^3$\\
    \midrule
    \multicolumn{5}{l}{Low-viscosity root}\\
    $c_0$ & $1.5620$ & $0$ & $0$ & $0$\\
    $c_1$ & $9.1509$ & $4.8634$ & $0$ & $0$\\
    $c_2$ & $6.5697$ & $10.4317$ & $0$ & $0$\\
    $c_3$ & $1.2015$ & $6$ & $0$ & $0$\\
    $\Delta_2$ & $7.8936$ & $42.8010$ & $57.7268$ & $0$\\
    $\Delta_3$ & $69.9787$ & $407.5385$ & $680.1809$ & $280.7470$\\
    \midrule
    \multicolumn{5}{l}{High-viscosity root}\\
    $c_0$ & $0.7262$ & $0$ & $0$ & $0$\\
    $c_1$ & $8.4141$ & $1.1670$ & $0$ & $0$\\
    $c_2$ & $6.0508$ & $8.5835$ & $0$ & $0$\\
    $c_3$ & $1.0170$ & $6$ & $0$ & $0$\\
    $\Delta_2$ & $6.1538$ & $36.6202$ & $50.3340$ & $0$\\
    $\Delta_3$ & $51.0272$ & $306.4441$ & $440.1057$ & $58.7395$\\
    \bottomrule
    \end{tabular}
\end{table}

The factor $\ell$ is the derivative of $a_m\tanh(\kappa S_{xy}/a_m)$ with respect to $S_{xy}$ at the root.
The variation $\delta S_{xy}=k\delta C-a\delta Y-Y\delta a$ supplies the last row of Eq.~\eqref{eq:gaussrh}.
To make the determinant evaluation reproducible, define $u=z+2k$, $b=\g+a$ and $R=X+Y$.
Expansion along the last row gives the characteristic polynomial
\begin{align}
    \mathcal H(z)&=(\tau z+1+\ell Y)u(u^2-4ab)\notag\\
    &\quad+\ell a[2Cu^2+2aRu+4a(a-b)C]\notag\\
    &\quad-\ell k u[Ru+2(a+b)C].
    \label{eq:gausspoly}
\end{align}
Writing Eq.~\eqref{eq:gausspoly} as $\mathcal H(z)=\sum_{j=0}^4 c_j z^j$ gives $c_4=\tau$.
For $\tau>0$, the quartic Routh--Hurwitz conditions can be written as positivity of $c_0,c_1,c_2,c_3$ and of
\begin{equation}
    \Delta_2=c_3c_2-\tau c_1,\qquad
    \Delta_3=\Delta_2c_1-c_3^2c_0 .
    \label{eq:rhconditions}
\end{equation}

%%%%%%%%%%%%%%%%%%%%%%%%%%%%%%
At $\g=1.47$, the three roots have $a=0.23056$, $0.37007$, $0.44583$ and viscosities $0.866$, $1.782$, $4.109$.
Table~\ref{tab:rh} gives the coefficients of $c_0,\ldots,c_3$ and of the determinants in Eq.~\eqref{eq:rhconditions} as polynomials in $\tau$ at the two outer roots.
Each polynomial has a positive constant term and nonnegative higher coefficients.
Both roots are therefore linearly stable for every $\tau>0$ at this rate. The middle root has $c_0\simeq-0.72755$.
Since $\mathcal H(z)\to+\infty$ as $z\to+\infty$, it has a positive real growth rate.
Perturbations with zero mass and zero second moments generate no feedback and evolve under the stable fixed-$a$ Ornstein--Uhlenbeck generator.
The first moments, which also decouple, evolve under $M$.

%%%%%%%%%%%%%%%%%%%%%%%%%%%%%%
\section{From a many-particle suspension to a local displacement}
\label{app:manybody}
%%%%%%%%%%%%%%%%%%%%%%%%%%%%%%
\subsection{Projected force and equilibrium potential}
\label{app:projection}
%%%%%%%%%%%%%%%%%%%%%%%%%%%%%%

Consider $N$ overdamped Brownian particles with positions $\Gamma=(\bm R_1,\ldots,\bm R_N)$ in two dimensions and interaction energy $H(\Gamma)$.
We take a constant scalar mobility $\mu_0$ for each particle, neglect hydrodynamic interactions, and impose simple shear.
The microscopic dynamics is
\begin{equation}
    \dd\bm R_i
    =\big[\g R_{iy}\bm e_x-\mu_0\nabla_i H\big]\dd t
    +\sqrt{2\mu_0 T}\,\dd\bm B_i ,
    \label{eq:mbmicro}
\end{equation}
where the $\bm B_i$ are independent two-dimensional standard Wiener processes.
A candidate for $\bm r$ in Eq.~\eqref{eq:potential} is the displacement $\bm q$ of particle 1 from the center of $m$ surrounding particles,
\begin{equation}
    \bm q=\sum_i w_i\bm R_i,\qquad
    w_1=1,\quad
    w_j=-1/m\ \ (j\text{ in cage}),
    \label{eq:mbq}
\end{equation}
with zero weight elsewhere.
The weights in Eq.~\eqref{eq:mbq} sum to zero, so the coordinate is invariant under a common translation.
We keep the particle labels fixed in the projection. Applying it to a liquid requires a cage that persists over the observation interval.
Reassigning neighbors introduces additional changes in $\bm q$.

Let $f(\bm q,t)$ be the probability density per unit area and $\langle\cdot\mid\bm q\rangle_t$ the microscopic ensemble average conditional on this displacement.
Projecting Eq.~\eqref{eq:mbmicro} gives
\begin{align}
    \partial_t f&=-\nabla_q\cdot\bm J_q,\notag\\
    %%%
    \bm J_q&=(\g q_y\bm e_x+\mu_q\bm f_{\rm c})f
    -\mu_q T\nabla_q f,\label{eq:mbflux}\\
    %%%
    \bm f_{\rm c}(\bm q,t)&=-\frac{1}{b}
    \left\langle\sum_i w_i\nabla_i H\,\middle|\,\bm q\right\rangle_t ,
    \notag
\end{align}
where $b=\sum_i w_i^2=1+1/m$ and $\mu_q=b\mu_0$. The affine drift follows by linearity of $\bm q$ and the diffusion coefficient by independence of the noises.
This marginal equation is exact for fixed labels. Its drift requires the conditional distribution of all the particles.

At zero shear in equilibrium, the microscopic probability current vanishes.
Integrating the Gibbs density over the hidden coordinates gives the potential of mean force $W_0$ up to an additive constant,
\begin{align}
    e^{-W_0(\bm q)/T}&\propto\int\dd\Gamma\,
    e^{-H(\Gamma)/T}\,
    \delta^{(2)}\!\left(\bm q-\sum_i w_i\bm R_i\right),\notag\\
    \bm f_{\rm c}^{\rm eq}(\bm q)&=-\nabla_q W_0(\bm q).
    \label{eq:mbpmf}
\end{align}
The second relation follows by setting $\bm J_q=0$ in Eq.~\eqref{eq:mbflux}.
For an isotropic ensemble, with $r=|\bm q|$ and $P_r(r)\,\dd r$ its radial probability, $W_0(r)=-T\log[P_r(r)/(2\pi r)]+\mathrm{const}$.
A maximum of $P_r$ at finite $r$ can arise from the area element alone.
The two minima of $V_0$ require maxima of the density per unit area at the center and at a finite radius, separated by a depleted annulus.
Conditional averaging and the conditions for approximating the dynamics of a reaction coordinate are discussed in Ref.~\cite{legoll2010}.

An example illustrates how the outer minimum can arise on eliminating the environment.
Suppose the surrounding particles admit two families of arrangements.
Within each family the tagged displacement is harmonically confined with variance $\ell^2$ per component.
One family favors $\bm q=0$. The other favors a displacement of length $r_0$ in a direction set by the cage. In an isotropic sample this direction is uniformly distributed.
Let $\pi_0$ be the equilibrium weight of the centered family. The family weights are distinct from the probabilities of finding the particle on either side of a chosen radius.
Averaging the two Gaussian densities over the cage orientation gives
\begin{align}
    e^{-W_0(r)/T}\propto{}&
    \pi_0\,e^{-r^2/(2\ell^2)}\notag\\
    &+(1-\pi_0)e^{-(r^2+r_0^2)/(2\ell^2)}
    I_0(r_0r/\ell^2),
    \label{eq:mbmixture}
\end{align}
where $I_0$ is the modified Bessel function in Eq.~\eqref{eq:bessel}.
For fixed $0<\pi_0<1$ and $r_0/\ell\gg1$, a depleted annulus separates the central peak from a ring near $r=r_0$.
At $r=r_0/2$ both terms are exponentially small in $r_0^2/\ell^2$, whereas the second term at $r=r_0$ is of order $\ell/r_0$.
Thus the mixture in Eq.~\eqref{eq:mbmixture} can produce two radial minima in the projected potential even though each conditional confinement has a single minimum.
At fixed landscape this density still defines a single equilibrium ensemble.
The two flowing states in Sec.~\ref{sec:branches} require the additional feedback described below.
The example assumes two families of arrangements.
Their existence, weights, and separation for particles with specified interactions must be established independently.

%%%%%%%%%%%%%%%%%%%%%%%%%%%%%%
\subsection{Shear distortion and mean-field closure}
\label{app:closure}
%%%%%%%%%%%%%%%%%%%%%%%%%%%%%%

At finite shear the stationary marginal can carry a probability current.
Its density alone does not determine the conditional force in Eq.~\eqref{eq:mbflux}.
Suppose this force is approximately conservative at a given slow cage anisotropy.
Describe the anisotropy by a dimensionless symmetric traceless tensor $C_{ij}$, for example the traceless second moment of neighbor positions about their center divided by their mean squared distance from that center.
In a homogeneous mean-field approximation we replace the local tensor by its spatial mean.
For an achiral isotropic reference ensemble, rotational symmetry gives the potential to first order in this mean tensor as
\begin{equation}
    W(\bm q\mid C)=W_0(r)-c(r)\,\hat q_i C_{ij}\hat q_j+O(C^2),
    \label{eq:mbtensor}
\end{equation}
where $\hat{\bm q}=\bm q/r$, repeated Cartesian indices are summed, and $c(r)$ has units of energy.
The contraction in Eq.~\eqref{eq:mbtensor} is $C_{xx}\cos 2\theta+C_{xy}\sin 2\theta$.
Retaining the shear component gives the angular dependence in Eq.~\eqref{eq:potential}.
Writing $c(r)=\lambda h(r)$ and $A=\lambda C_{xy}$ defines the energy scale $\lambda$ for the chosen profile.
The radial function $h$, the neglect of the normal component, and the use of this linear coupling at finite distortion are additional assumptions.
With $W_0$ represented by $V_0$ and $\mu=\mu_q$, Eq.~\eqref{eq:mbflux} then gives the uniform-mobility one-body equation of Sec.~\ref{sec:model}.

Closing the feedback requires a dynamical assumption.
Let $S$ be the macroscopic particle shear stress divided by the number density, in the sign convention of Sec.~\ref{sec:model}.
Suppose a single structural mode relaxes toward a value proportional to this stress,
\begin{equation}
    \tau_C\dot C_{xy}=-C_{xy}+\chi_S S .
    \label{eq:mbmode}
\end{equation}
Here $\tau_C$ is its relaxation time and $\chi_S$ its stress susceptibility.
Then $A=\lambda C_{xy}$ obeys the feedback law with $\tau=\tau_C$ and $\kappa=\lambda\chi_S$, provided the one-body stress represents $S$.
In particular, Eq.~\eqref{eq:symmoment} is a moment identity for the one-body drag tensor.
Its use for a suspension requires a comparison with the microscopic stress, including the stress carried by surrounding particles.
The projection leaves both this identification and the outer dry-friction threshold undetermined.

The zero-shear displacement histogram tests $V_0$.
Under shear, measuring the conditional drift at fixed $\bm q$ as cage anisotropy varies tests the force component proportional to $\nabla_q[h(r)\sin 2\theta]$.
A controlled structural bias at fixed rate can then measure $\partial_A S_{\rm st}$ independently of the response of cage anisotropy to stress.
With $A=\lambda C_{xy}$, the assumed structural response gives $\dd A_{\rm st}/\dd S=\lambda\chi_S$. The unit-gain condition is then $\lambda\chi_S(\partial_A S_{\rm st})_{\g}=1$. A regular fold must also satisfy self-consistency and the nondegeneracy conditions in Eq.~\eqref{eq:regularfold}.
The threshold in Sec.~\ref{sec:kappa} applies to the specified one-body potential.
Predicting a threshold for given many-particle interactions requires obtaining these responses from the particle dynamics.

%%%%%%%%%%%%%%%%%%%%%%%%%%%%%%

%%%%%%%%%%%%%%%%%%%%%%%%%%%%%%

\begin{thebibliography}{99}
\bibitem{p1}
    H. A. Barnes,
    Shear-thickening (dilatancy) in suspensions of nonaggregating solid particles dispersed in Newtonian liquids,
    \href{https://doi.org/10.1122/1.550017}
    {J. Rheol. \textbf{33}, 329 (1989)}.

\bibitem{p4}
    D. Lootens, H. van Damme, Y. Hémar, and P. Hébraud,
    Dilatant Flow of Concentrated Suspensions of Rough Particles,
    \href{https://doi.org/10.1103/physrevlett.95.268302}
    {Phys. Rev. Lett. \textbf{95}, 268302 (2005)}.

\bibitem{p6}
    E. Brown, N. A. Forman, C. S. Orellana, H. Zhang, B. W. Maynor, D. E. Betts, J. M. DeSimone, and H. M. Jaeger,
    Generality of shear thickening in dense suspensions,
    \href{https://doi.org/10.1038/nmat2627}
    {Nat. Mater. \textbf{9}, 220 (2010)}.

\bibitem{p8}
    E. Brown and H. M. Jaeger,
    Dynamic jamming point for shear thickening suspensions,
    \href{https://doi.org/10.1103/PhysRevLett.103.086001}
    {Phys. Rev. Lett. \textbf{103}, 086001 (2009)}.

\bibitem{p5}
    C. D. Cwalina and N. J. Wagner,
    Material properties of the shear-thickened state in concentrated near hard-sphere colloidal dispersions,
    \href{https://doi.org/10.1122/1.4876935}
    {J. Rheol. \textbf{58}, 949 (2014)}.

\bibitem{n67}
    R. Seto and G. G. Giusteri,
    Normal stress differences in dense suspensions,
    \href{https://doi.org/10.1017/jfm.2018.743}
    {J. Fluid Mech. \textbf{857}, 200 (2018)}.

\bibitem{p3}
    E. Brown and H. M. Jaeger,
    Shear thickening in concentrated suspensions: phenomenology, mechanisms and relations to jamming,
    \href{https://doi.org/10.1088/0034-4885/77/4/046602}
    {Rep. Prog. Phys. \textbf{77}, 046602 (2014)}.

\bibitem{n6}
    J. F. Morris,
    Shear Thickening of Concentrated Suspensions: Recent Developments and Relation to Other Phenomena,
    \href{https://doi.org/10.1146/annurev-fluid-010816-060128}
    {Annu. Rev. Fluid Mech. \textbf{52}, 121 (2020)}.

\bibitem{ness}
    C. Ness, R. Seto, and R. Mari,
    The Physics of Dense Suspensions,
    \href{https://doi.org/10.1146/annurev-conmatphys-031620-105938}
    {Annu. Rev. Condens. Matter Phys. \textbf{13}, 97 (2022)}.

\bibitem{p7}
    S. R. Waitukaitis and H. M. Jaeger,
    Impact-activated solidification of dense suspensions via dynamic jamming fronts,
    \href{https://doi.org/10.1038/nature11187}
    {Nature \textbf{487}, 205 (2012)}.

\bibitem{p2}
    J. Mewis and N. J. Wagner,
    \textit{Colloidal Suspension Rheology}
    \href{https://doi.org/10.1017/cbo9780511977978}
    {(Cambridge University Press, Cambridge, 2011)}.

\bibitem{n49}
    I. M. Krieger,
    A Dimensional Approach to Colloid Rheology,
    \href{https://doi.org/10.1122/1.548947}
    {Transactions of the Society of Rheology \textbf{7}, 101 (1963)}.

\bibitem{n7}
    M. M. Denn and J. F. Morris,
    Rheology of Non-Brownian Suspensions,
    \href{https://doi.org/10.1146/annurev-chembioeng-060713-040221}
    {Annu. Rev. Chem. Biomol. Eng. \textbf{5}, 203 (2014)}.

\bibitem{n5}
    É. Guazzelli and O. Pouliquen,
    Rheology of dense granular suspensions,
    \href{https://doi.org/10.1017/jfm.2018.548}
    {J. Fluid Mech. \textbf{852}, P1 (2018)}.

\bibitem{n48}
    M. Maxey,
    Simulation Methods for Particulate Flows and Concentrated Suspensions,
    \href{https://doi.org/10.1146/annurev-fluid-122414-034408}
    {Annu. Rev. Fluid Mech. \textbf{49}, 171 (2017)}.

\bibitem{n63}
    F. Gadala-Maria and A. Acrivos,
    Shear-Induced Structure in a Concentrated Suspension of Solid Spheres,
    \href{https://doi.org/10.1122/1.549584}
    {J. Rheol. \textbf{24}, 799 (1980)}.

\bibitem{n64}
    D. Leighton and A. Acrivos,
    Measurement of shear-induced self-diffusion in concentrated suspensions of spheres,
    \href{https://doi.org/10.1017/s0022112087000880}
    {J. Fluid Mech. \textbf{177}, 109 (1987)}.

\bibitem{n66}
    J. F. Brady and J. F. Morris,
    Microstructure of strongly sheared suspensions and its impact on rheology and diffusion,
    \href{https://doi.org/10.1017/s0022112097006320}
    {J. Fluid Mech. \textbf{348}, 103 (1997)}.

\bibitem{n51}
    G. Ovarlez, F. Bertrand, and S. Rodts,
    Local determination of the constitutive law of a dense suspension of noncolloidal particles through magnetic resonance imaging,
    \href{https://doi.org/10.1122/1.2188528}
    {J. Rheol. \textbf{50}, 259 (2006)}.

\bibitem{n52}
    C. Ness and J. Sun,
    Flow regime transitions in dense non-Brownian suspensions: Rheology, microstructural characterization, and constitutive modeling,
    \href{https://doi.org/10.1103/physreve.91.012201}
    {Phys. Rev. E \textbf{91}, 012201 (2015)}.

\bibitem{p11}
    R. Seto, R. Mari, J. F. Morris, and M. M. Denn,
    Discontinuous Shear Thickening of Frictional Hard-Sphere Suspensions,
    \href{https://doi.org/10.1103/physrevlett.111.218301}
    {Phys. Rev. Lett. \textbf{111}, 218301 (2013)}.

\bibitem{p9}
    R. Mari, R. Seto, J. F. Morris, and M. M. Denn,
    Shear thickening, frictionless and frictional rheologies in non-Brownian suspensions,
    \href{https://doi.org/10.1122/1.4890747}
    {J. Rheol. \textbf{58}, 1693 (2014)}.

\bibitem{n14}
    N. Fernandez, R. Mani, D. Rinaldi, D. Kadau, M. Mosquet, H. Lombois-Burger, J. Cayer-Barrioz, H. J. Herrmann, N. D. Spencer, and L. Isa,
    Microscopic Mechanism for Shear Thickening of Non-Brownian Suspensions,
    \href{https://doi.org/10.1103/physrevlett.111.108301}
    {Phys. Rev. Lett. \textbf{111}, 108301 (2013)}.

\bibitem{n20}
    M. Maiti and C. Heussinger,
    Rheology near jamming: The influence of lubrication forces,
    \href{https://doi.org/10.1103/physreve.89.052308}
    {Phys. Rev. E \textbf{89}, 052308 (2014)}.

\bibitem{n93}
    N. Y. C. Lin, B. M. Guy, M. Hermes, C. Ness, J. Sun, W. C. K. Poon, and I. Cohen,
    Hydrodynamic and Contact Contributions to Continuous Shear Thickening in Colloidal Suspensions,
    \href{https://doi.org/10.1103/physrevlett.115.228304}
    {Phys. Rev. Lett. \textbf{115}, 228304 (2015)}.

\bibitem{n15}
    J. Comtet, G. Chatté, A. Niguès, L. Bocquet, A. Siria, and A. Colin,
    Pairwise frictional profile between particles determines discontinuous shear thickening transition in non-colloidal suspensions,
    \href{https://doi.org/10.1038/ncomms15633}
    {Nat. Commun. \textbf{8}, 15633 (2017)}.

\bibitem{n133}
    J. R. Royer, D. L. Blair, and S. D. Hudson,
    Rheological Signature of Frictional Interactions in Shear Thickening Suspensions,
    \href{https://doi.org/10.1103/physrevlett.116.188301}
    {Phys. Rev. Lett. \textbf{116}, 188301 (2016)}.

\bibitem{n55}
    M. Trulsson, E. DeGiuli, and M. Wyart,
    Effect of friction on dense suspension flows of hard particles,
    \href{https://doi.org/10.1103/physreve.95.012605}
    {Phys. Rev. E \textbf{95}, 012605 (2017)}.

\bibitem{n59}
    W. Chèvremont, B. Chareyre, and H. Bodiguel,
    Quantitative study of the rheology of frictional suspensions: Influence of friction coefficient in a large range of viscous numbers,
    \href{https://doi.org/10.1103/physrevfluids.4.064302}
    {Phys. Rev. Fluids \textbf{4}, 064302 (2019)}.

\bibitem{n61}
    J. A. Richards, R. E. O'Neill, and W. C. K. Poon,
    Turning a yield-stress calcite suspension into a shear-thickening one by tuning inter-particle friction,
    \href{https://doi.org/10.1007/s00397-020-01247-z}
    {Rheol. Acta \textbf{60}, 97 (2021)}.

\bibitem{n10}
    G. Bossis, P. Boustingorry, Y. Grasselli, A. Meunier, R. Morini, A. Zubarev, and O. Volkova,
    Discontinuous shear thickening in the presence of polymers adsorbed on the surface of calcium carbonate particles,
    \href{https://doi.org/10.1007/s00397-017-1005-4}
    {Rheol. Acta \textbf{56}, 415 (2017)}.

\bibitem{n109}
    N. Park, V. Rathee, D. L. Blair, and J. C. Conrad,
    Contact Networks Enhance Shear Thickening in Attractive Colloid-Polymer Mixtures,
    \href{https://doi.org/10.1103/physrevlett.122.228003}
    {Phys. Rev. Lett. \textbf{122}, 228003 (2019)}.

\bibitem{n110}
    J. A. Richards, B. M. Guy, E. Blanco, M. Hermes, G. Poy, and W. C. K. Poon,
    The role of friction in the yielding of adhesive non-Brownian suspensions,
    \href{https://doi.org/10.1122/1.5132395}
    {J. Rheol. \textbf{64}, 405 (2020)}.

\bibitem{n113}
    S. Pednekar, J. Chun, and J. F. Morris,
    Simulation of shear thickening in attractive colloidal suspensions,
    \href{https://doi.org/10.1039/c6sm02553f}
    {Soft Matter \textbf{13}, 1773 (2017)}.

\bibitem{n114}
    A. Singh, S. Pednekar, J. Chun, M. M. Denn, and J. F. Morris,
    From Yielding to Shear Jamming in a Cohesive Frictional Suspension,
    \href{https://doi.org/10.1103/physrevlett.122.098004}
    {Phys. Rev. Lett. \textbf{122}, 098004 (2019)}.

\bibitem{n12}
    M. E. Cates, J. P. Wittmer, J. P. Bouchaud, and P. Claudin,
    Jamming, Force Chains, and Fragile Matter,
    \href{https://doi.org/10.1103/physrevlett.81.1841}
    {Phys. Rev. Lett. \textbf{81}, 1841 (1998)}.

\bibitem{p12}
    D. Bi, J. Zhang, B. Chakraborty, and R. P. Behringer,
    Jamming by shear,
    \href{https://doi.org/10.1038/nature10667}
    {Nature \textbf{480}, 355 (2011)}.

\bibitem{setofragility2019}
    R. Seto, A. Singh, B. Chakraborty, M. M. Denn, and J. F. Morris,
    Shear jamming and fragility in dense suspensions,
    \href{https://doi.org/10.1007/s10035-019-0931-5}
    {Granul. Matter \textbf{21}, 82 (2019)}.

\bibitem{p10}
    M. Otsuki and H. Hayakawa,
    Critical scaling near jamming transition for frictional granular particles,
    \href{https://doi.org/10.1103/physreve.83.051301}
    {Phys. Rev. E \textbf{83}, 051301 (2011)}.

\bibitem{p13}
    M. P. Ciamarra, R. Pastore, M. Nicodemi, and A. Coniglio,
    Jamming phase diagram for frictional particles,
    \href{https://doi.org/10.1103/physreve.84.041308}
    {Phys. Rev. E \textbf{84}, 041308 (2011)}.

\bibitem{n24}
    A. J. Liu and S. R. Nagel,
    The Jamming Transition and the Marginally Jammed Solid,
    \href{https://doi.org/10.1146/annurev-conmatphys-070909-104045}
    {Annu. Rev. Condens. Matter Phys. \textbf{1}, 347 (2010)}.

\bibitem{n37}
    C. Heussinger and J. L. Barrat,
    Jamming Transition as Probed by Quasistatic Shear Flow,
    \href{https://doi.org/10.1103/physrevlett.102.218303}
    {Phys. Rev. Lett. \textbf{102}, 218303 (2009)}.

\bibitem{p77}
    F. Boyer, É. Guazzelli, and O. Pouliquen,
    Unifying Suspension and Granular Rheology,
    \href{https://doi.org/10.1103/physrevlett.107.188301}
    {Phys. Rev. Lett. \textbf{107}, 188301 (2011)}.

\bibitem{n35}
    E. DeGiuli, G. Düring, E. Lerner, and M. Wyart,
    Unified theory of inertial granular flows and non-Brownian suspensions,
    \href{https://doi.org/10.1103/physreve.91.062206}
    {Phys. Rev. E \textbf{91}, 062206 (2015)}.

\bibitem{n38}
    B. Andreotti, J. L. Barrat, and C. Heussinger,
    Shear Flow of Non-Brownian Suspensions Close to Jamming,
    \href{https://doi.org/10.1103/physrevlett.109.105901}
    {Phys. Rev. Lett. \textbf{109}, 105901 (2012)}.

\bibitem{n40}
    G. Düring, E. Lerner, and M. Wyart,
    Length scales and self-organization in dense suspension flows,
    \href{https://doi.org/10.1103/physreve.89.022305}
    {Phys. Rev. E \textbf{89}, 022305 (2014)}.

\bibitem{n92}
    B. M. Guy, M. Hermes, and W. C. K. Poon,
    Towards a Unified Description of the Rheology of Hard-Particle Suspensions,
    \href{https://doi.org/10.1103/physrevlett.115.088304}
    {Phys. Rev. Lett. \textbf{115}, 088304 (2015)}.

\bibitem{p20}
    M. Wyart and M. E. Cates,
    Discontinuous Shear Thickening without Inertia in Dense Non-Brownian Suspensions,
    \href{https://doi.org/10.1103/physrevlett.112.098302}
    {Phys. Rev. Lett. \textbf{112}, 098302 (2014)}.

\bibitem{holmes2005}
    C. B. Holmes, M. E. Cates, M. Fuchs, and P. Sollich,
    Glass transitions and shear thickening suspension rheology,
    \href{https://doi.org/10.1122/1.1814114}{J. Rheol. \textbf{49}, 237 (2005)}.

\bibitem{p23}
    D. L. Koch and R. J. Hill,
    Inertial effects in suspension and porous-media flows,
    \href{https://doi.org/10.1146/annurev.fluid.33.1.619}
    {Annu. Rev. Fluid Mech. \textbf{33}, 619 (2001)}.

\bibitem{p30}
    H. K. Tsao and D. L. Koch,
    Simple shear flows of dilute gas--solid suspensions,
    \href{https://doi.org/10.1017/s0022112095002114}
    {J. Fluid Mech. \textbf{296}, 211 (1995)}.

\bibitem{p32}
    S. Saha and M. Alam,
    Revisiting ignited--quenched transition and the non-Newtonian rheology of a sheared dilute gas--solid suspension,
    \href{https://doi.org/10.1017/jfm.2017.722}
    {J. Fluid Mech. \textbf{833}, 206 (2017)}.

\bibitem{hayakawa2019}
    H. Hayakawa and S. Takada,
    Kinetic theory of discontinuous rheological phase transition for a dilute inertial suspension,
    \href{https://doi.org/10.1093/ptep/ptz075}
    {Prog. Theor. Exp. Phys. \textbf{2019}, 083J01 (2019)}.

\bibitem{hayakawa2005}
    H. Hayakawa,
    Langevin equation with Coulomb friction,
    \href{https://doi.org/10.1016/j.physd.2004.12.011}
    {Physica D \textbf{205}, 48 (2005)}.

\bibitem{n138}
    R. Mari and R. Seto,
    Force transmission and the order parameter of shear thickening,
    \href{https://doi.org/10.1039/c9sm01223k}
    {Soft Matter \textbf{15}, 6650 (2019)}.

\bibitem{n135}
    A. Singh, R. Mari, M. M. Denn, and J. F. Morris,
    A constitutive model for simple shear of dense frictional suspensions,
    \href{https://doi.org/10.1122/1.4999237}
    {J. Rheol. \textbf{62}, 457 (2018)}.

\bibitem{n136}
    A. S. Baumgarten and K. Kamrin,
    A general constitutive model for dense, fine-particle suspensions validated in many geometries,
    \href{https://doi.org/10.1073/pnas.1908065116}
    {Proc. Natl. Acad. Sci. U.S.A. \textbf{116}, 20828 (2019)}.

\bibitem{n137}
    J. Dong and M. Trulsson,
    Analog of discontinuous shear thickening flows under confining pressure,
    \href{https://doi.org/10.1103/physrevfluids.2.081301}
    {Phys. Rev. Fluids \textbf{2}, 081301 (2017)}.

\bibitem{n50}
    G. G. Giusteri and R. Seto,
    A theoretical framework for steady-state rheometry in generic flow conditions,
    \href{https://doi.org/10.1122/1.4986840}
    {J. Rheol. \textbf{62}, 713 (2018)}.

\bibitem{p16}
    H. Nakanishi and N. Mitarai,
    Shear Thickening Oscillation in a Dilatant Fluid,
    \href{https://doi.org/10.1143/jpsj.80.033801}
    {J. Phys. Soc. Jpn. \textbf{80}, 033801 (2011)}.

\bibitem{p17}
    H. Nakanishi, S.-i. Nagahiro, and N. Mitarai,
    Fluid dynamics of dilatant fluids,
    \href{https://doi.org/10.1103/physreve.85.011401}
    {Phys. Rev. E \textbf{85}, 011401 (2012)}.

\bibitem{p18}
    S.-i. Nagahiro, H. Nakanishi, and N. Mitarai,
    Experimental observation of shear thickening oscillation,
    \href{https://doi.org/10.1209/0295-5075/104/28002}
    {EPL \textbf{104}, 28002 (2013)}.

\bibitem{p19}
    M. Grob, A. Zippelius, and C. Heussinger,
    Rheological chaos of frictional grains,
    \href{https://doi.org/10.1103/physreve.93.030901}
    {Phys. Rev. E \textbf{93}, 030901 (2016)}.

\bibitem{n94}
    V. Rathee, D. L. Blair, and J. S. Urbach,
    Localized stress fluctuations drive shear thickening in dense suspensions,
    \href{https://doi.org/10.1073/pnas.1703871114}
    {Proc. Natl. Acad. Sci. U.S.A. \textbf{114}, 8740 (2017)}.

\bibitem{n96}
    M. Hermes, B. M. Guy, W. C. K. Poon, G. Poy, M. E. Cates, and M. Wyart,
    Unsteady flow and particle migration in dense, non-Brownian suspensions,
    \href{https://doi.org/10.1122/1.4953814}
    {J. Rheol. \textbf{60}, 905 (2016)}.

\bibitem{n68}
    E. Han, M. Wyart, I. R. Peters, and H. M. Jaeger,
    Shear fronts in shear-thickening suspensions,
    \href{https://doi.org/10.1103/physrevfluids.3.073301}
    {Phys. Rev. Fluids \textbf{3}, 073301 (2018)}.

\bibitem{n97}
    R. N. Chacko, R. Mari, M. E. Cates, and S. M. Fielding,
    Dynamic Vorticity Banding in Discontinuously Shear Thickening Suspensions,
    \href{https://doi.org/10.1103/physrevlett.121.108003}
    {Phys. Rev. Lett. \textbf{121}, 108003 (2018)}.

\bibitem{n19}
    S.-i. Nagahiro and H. Nakanishi,
    Negative pressure in shear thickening band of a dilatant fluid,
    \href{https://doi.org/10.1103/physreve.94.062614}
    {Phys. Rev. E \textbf{94}, 062614 (2016)}.

\bibitem{n111}
    B. M. Guy, J. A. Richards, D. J. M. Hodgson, E. Blanco, and W. C. K. Poon,
    Constraint-Based Approach to Granular Dispersion Rheology,
    \href{https://doi.org/10.1103/physrevlett.121.128001}
    {Phys. Rev. Lett. \textbf{121}, 128001 (2018)}.

\bibitem{n117}
    B. M. Guy, C. Ness, M. Hermes, L. J. Sawiak, J. Sun, and W. C. K. Poon,
    Testing the Wyart--Cates model for non-Brownian shear thickening using bidisperse suspensions,
    \href{https://doi.org/10.1039/c9sm00041k}
    {Soft Matter \textbf{16}, 229 (2020)}.

\bibitem{ramaswamy2023}
    M. Ramaswamy, I. Griniasty, D. B. Liarte, A. Shetty, E. Katifori, E. Del Gado, J. P. Sethna, B. Chakraborty, and I. Cohen,
    Universal scaling of shear thickening transitions,
    \href{https://doi.org/10.1122/8.0000697}
    {J. Rheol. \textbf{67}, 1189 (2023)}.

\bibitem{maribrownian2015}
    R. Mari, R. Seto, J. F. Morris, and M. M. Denn,
    Discontinuous shear thickening in Brownian suspensions by dynamic simulation,
    \href{https://doi.org/10.1073/pnas.1515477112}
    {Proc. Natl. Acad. Sci. U.S.A. \textbf{112}, 15326 (2015)}.

\bibitem{p34}
    V. Garzó, S. Tenneti, S. Subramaniam, and C. M. Hrenya,
    Enskog kinetic theory for monodisperse gas--solid flows,
    \href{https://doi.org/10.1017/jfm.2012.404}
    {J. Fluid Mech. \textbf{712}, 129 (2012)}.

\bibitem{p35}
    H. Hayakawa, S. Takada, and V. Garzó,
    Kinetic theory of shear thickening for a moderately dense gas-solid suspension: From discontinuous thickening to continuous thickening,
    \href{https://doi.org/10.1103/physreve.96.042903}
    {Phys. Rev. E \textbf{96}, 042903 (2017)}.
    Erratum, \href{https://doi.org/10.1103/PhysRevE.101.069904}
    {Phys. Rev. E \textbf{101}, 069904 (2020)}.

\bibitem{takadaenskog2020}
    S. Takada, H. Hayakawa, A. Santos, and V. Garz\'{o},
    Enskog kinetic theory of rheology for a moderately dense inertial suspension,
    \href{https://doi.org/10.1103/PhysRevE.102.022907}
    {Phys. Rev. E \textbf{102}, 022907 (2020)}.

\bibitem{takadahara2022}
    S. Takada, K. Hara, and H. Hayakawa,
    Kinetic theory of discontinuous shear thickening of a moderately dense inertial suspension of frictionless soft particles,
    \href{https://doi.org/10.1093/ptep/ptaf008}
    {Prog. Theor. Exp. Phys. \textbf{2025}, 023J01 (2025)}.

\bibitem{n75}
    Y. Madraki, A. Oakley, A. Nguyen Le, A. Colin, G. Ovarlez, and S. Hormozi,
    Shear thickening in dense non-Brownian suspensions: Viscous to inertial transition,
    \href{https://doi.org/10.1122/1.5129680}
    {J. Rheol. \textbf{64}, 227 (2020)}.

\bibitem{n91}
    C. Ness and J. Sun,
    Shear thickening regimes of dense non-Brownian suspensions,
    \href{https://doi.org/10.1039/c5sm02326b}
    {Soft Matter \textbf{12}, 914 (2016)}.

\bibitem{p46}
    T. Kawasaki, A. Ikeda, and L. Berthier,
    Thinning or thickening? Multiple rheological regimes in dense suspensions of soft particles,
    \href{https://doi.org/10.1209/0295-5075/107/28009}
    {EPL \textbf{107}, 28009 (2014)}.

\bibitem{n89}
    M. Trulsson, M. Bouzid, J. Kurchan, E. Clément, P. Claudin, and B. Andreotti,
    Athermal analogue of sheared dense Brownian suspensions,
    \href{https://doi.org/10.1209/0295-5075/111/18001}
    {EPL \textbf{111}, 18001 (2015)}.

\bibitem{p55}
    S. Takada and H. Hayakawa,
    Rheology of dilute cohesive granular gases,
    \href{https://doi.org/10.1103/physreve.97.042902}
    {Phys. Rev. E \textbf{97}, 042902 (2018)}.

\bibitem{legoll2010}
    F. Legoll and T. Leli\`{e}vre,
    Effective dynamics using conditional expectations,
    \href{https://doi.org/10.1088/0951-7715/23/9/006}
    {Nonlinearity \textbf{23}, 2131 (2010)}.
\end{thebibliography}
\end{document}